\documentclass[aps,prd,twocolumn,superscriptaddress,floatfix,nofootinbib]{revtex4-2}

\usepackage{amsmath,amssymb,amsfonts}
\usepackage{bm}
\usepackage{graphicx}
\pdfoutput=1
\usepackage[dvipsnames]{xcolor}
\usepackage{hyperref}
\hypersetup{colorlinks=true,linkcolor=blue,citecolor=blue,urlcolor=blue}
\usepackage{orcidlink}

\newcommand{\dd}{\mathrm{d}}
\newcommand{\Ds}{D_s}
\newcommand{\kone}{\kappa_1}
\newcommand{\ktwo}{\kappa_2}

\begin{document}

\title{Can gravitational waves probe causal set discreteness? From particle swerves
to motional narrowing}

\author{Stylianos A.\ Tsilioukas\,\orcidlink{0009-0003-3051-3405}}
\email{tsilioukas@sch.gr}
\affiliation{National Observatory of Athens, Lofos Nymfon, 11852 Athens, Greece}

\author{Emmanuel N. Saridakis\,\orcidlink{0000-0003-1500-0874}}
\email{msaridak@noa.gr}
\affiliation{National Observatory of Athens, Lofos Nymfon, 11852 Athens, Greece}
\affiliation{CAS Key Laboratory for Researches in Galaxies and Cosmology,
Department of Astronomy, \\
University of Science and Technology of China, Hefei,
Anhui 230026, P.R. China}
\affiliation{\mbox{Departamento de Matem\'{a}ticas, Universidad Cat\'{o}lica
del
Norte,
Avda.
Angamos 0610, Casilla 1280 Antofagasta, Chile}}

\author{Spyros~Basilakos\,\orcidlink{0000-0001-5066-0259}}
\email{svasil@academyofathens.gr}
\affiliation{National Observatory of Athens, Lofos Nymfon, 11852 Athens, Greece}
\affiliation{Academy of Athens, Research Center for Astronomy and Applied
Mathematics, Soranou Efesiou 4, 11527, Athens, Greece}
\affiliation{School of Sciences, European University Cyprus, Diogenes Street,
Engomi, 1516 Nicosia, Cyprus}

\author{Andronikos Paliathanasis\,\orcidlink{0000-0002-9966-5517}}
\email{anpaliat@phys.uoa.gr}
\affiliation{Institute of Systems Science, Durban University of Technology, Durban
4000,
South Africa}
\affiliation{Centro de Investigaci\'on, Innovaci\'on y Creaci\'on (CIIC) \&
Departamento de
Ciencias Matem\'{a}ticas y F\'{\i}sicas, Facultad de Ingenier\'{\i}a,
Universidad Cat\'olica de Temuco, Temuco, Chile}

\begin{abstract}
Causal set theory realizes spacetime discreteness while preserving Lorentz
invariance, raising the question of whether such discreteness can be detected
through the propagation of gravitational waves. The low energy of their
constituent gravitons and their phase coherence over cosmological distances
make gravitational waves  suitable probes of swerves, namely
the stochastic diffusion and drift of particle energies. We solve exactly
the massless swerve equation in an expanding Universe and we establish the
conditions under which classical waves inherit the kinetic law of their
quanta. For sufficiently long-lived correlations across wavefronts, we derive
two parametrized post-Einsteinian phase corrections and forecast sensitivities
to energy diffusion nine to seventeen orders of magnitude below existing
photon bounds. Remarkably, analytical and numerical investigations of four
propagation prescriptions on sprinkled causal sets reveal microscopic
correlation times. Consequently, motional narrowing strongly suppresses
the observable signatures across all gravitational-wave bands, preventing
these sensitivities from translating into constraints on the causal set
models examined. Our results reconcile particle swerves with coherent wave
propagation, motivate a field-level reassessment of existing photon bounds,
and reveal a fundamental limitation of quantum gravity phenomenology based
solely on particle dynamics.
\end{abstract}

\maketitle

 %=====================================================================
\section{Introduction}
\label{sec:intro}

General relativity has passed every test performed so far, from the Solar System to
the strong-field regime of merging
black holes \cite{LIGOScientific:2016aoc}. Nevertheless, a consistent quantum theory
of gravity remains elusive.
A number of approaches suggest that, at the Planck scale, the smooth spacetime
continuum is replaced by some kind of
discrete or fuzzy structure
\cite{Mattingly:2005re,Addazi:2021xuf,AlvesBatista:2023wqm}. Since the Planck
length is far smaller than the scales
that can be probed directly, such traces can only be found in effects that accumulate
over large distances or over large
numbers of events. Therefore, cosmology and the propagation of signals over
cosmological distances are the natural places
to look for them.

The observed accelerated expansion of the Universe
\cite{SupernovaSearchTeam:1998fmf,SupernovaCosmologyProject:1998vns},
the cosmological constant problem \cite{Weinberg:1988cp} and observational tensions
\cite{Abdalla:2022yfr,CosmoVerseNetwork:2025alb} motivate the investigation of
dynamical dark energy and modified gravity
\cite{CANTATA:2021asi,Nojiri:2003ft,Capozziello:2011et,Clifton:2011jh,Cai:2015emx,
Nojiri:2017ncd}.
Of particular interest is the Gauss-Bonnet term
\cite{Lovelock:1971yv,Zwiebach:1985uq}, which in four dimensions is a topological
invariant. In its presence, topology changes can induce an effective dark energy
sector both at microscopic scales
\cite{Hawking:1978pog,Tsilioukas:2023tdw,Tsilioukas:2024pos,Anagnostopoulos:2025tax}
and at macroscopic scales through black hole formation and mergers, within the
gravity-thermodynamics approach
\cite{Jacobson:1995ab,Cai:2005ra,Wald:1993nt,Tsilioukas:2024seh,Petronikolou:2025mlm,
Tsilioukas:2026gvy} (for a review see \cite{Saridakis:2026vxo}).

In the continuum, a change of topology requires either a degenerate metric or a
departure from the Lorentzian signature
\cite{Geroch:1967fs,Sorkin:1997gi}. Causal set theory (CST)
\cite{Bombelli:1987aa,Surya:2019ndm} is an approach to quantum
gravity in which this obstacle does not exist. In particular, spacetime is
fundamentally a locally
finite partially ordered set, in
which the order relation represents causal precedence and the number of elements
gives the spacetime volume. Among its
cosmological implications are the everpresent cosmological constant
\cite{Sorkin:1990bh,Ahmed:2002mj} and the contribution
of the Gauss-Bonnet term to the cosmological constant \cite{Tsilioukas:2026xvc}. It
is therefore natural to ask whether
spacetime discreteness can also be seen directly in the propagation of gravitational
waves (GWs).

Quantum gravity phenomenology has focused mainly on violations of Lorentz invariance
\cite{Mattingly:2005re,Addazi:2021xuf,AlvesBatista:2023wqm}. GWs impose
strong constraints on these effects, for instance on their propagation speed at the
level of one part in $10^{15}$ from
GW170817 and its electromagnetic counterpart
\cite{LIGOScientific:2017vwq,LIGOScientific:2017zic}, while phase coherent
tests provide additional bounds \cite{Wang:2025liv}. Moreover, deviations from
general relativity can affect the GW
amplitude without modifying the propagation speed
\cite{Cai:2018rzd,Nunes:2018evm}. Furthermore, the Einstein
Telescope (ET) \cite{Punturo:2010zz}
and the Laser Interferometer Space Antenna (LISA) \cite{LISA:2017pwj} will improve
these tests considerably. On the other
hand, in CST Poisson sprinkling makes the discreteness statistically Lorentz
invariant \cite{Bombelli:2006nm}, however at the price of nonlocality
\cite{Sorkin:2007qi}.

Nevertheless, discreteness can still make the propagation of a particle stochastic,
leading to Lorentz-invariant
diffusion of its four momentum on the mass shell \cite{Dowker:2003hb}. For massless
particles the worldlines remain null
geodesics, while the energy diffuses and drifts with rates set by two constants,
$\kone$ and $\ktwo$. The blackbody
spectrum of the cosmic microwave background (CMB) gives $\kone<3\times10^{-44}$ and
$|\ktwo|\lesssim10^{-43}\,\mathrm{J\,s^{-1}}$ for photons \cite{Philpott:2008vd},  in
the
notation of \cite{Philpott:2008vd} and with each parameter varied
separately,
while massive swerves are also
constrained \cite{Kaloper:2006pj}, and this type of covariant Brownian motion has
been
proposed as a model of dark matter
\cite{Albertini:2024sdm}. Recently, it was estimated that LISA could improve the
massless bounds by more than twelve
orders of magnitude through the distortion of stochastic GW backgrounds
\cite{Mentasti:2025cov}.

The study of fields on causal sets has followed a separate route, including retarded
propagators
\cite{Johnston:2008za,Hinrichsen:2026lnk}, nonlocal d'Alembertians
\cite{Sorkin:2007qi,Benincasa:2010ac,Dowker:2013vba,Aslanbeigi:2014zva},
a recent local operator \cite{Boguna:2025loc}, and the statistics of causal set
fluctuations \cite{Moradi:2024fluc}.
The work closest to ours is \cite{Dowker:2010pq}, in which no loss of classical
coherence was found. Hence, the
phenomenology of causal sets contains two results that are not obviously compatible.
On the one hand individual quanta
swerve, while on the other hand waves propagate coherently.

Resolved GW signals are a promising probe of swerves for two reasons. Firstly,
matched filtering follows the phase of
the signal over $10^3$ cycles for ground-based detectors and up to $10^6$ cycles for
LISA. Secondly, the relative size
of a swerve increases as the energy of the quantum decreases. However, as pointed out
in \cite{Mentasti:2025cov}, the
swerve model describes point particles, and a Lorentz-invariant diffusion for the
field $h_{\mu\nu}$ itself has not been
formulated. In particular, it is not clear whether a coherent classical wave inherits
the kinetic law of its quanta. Hence, in  this work we are interested in addressing
this question, first in general terms
and then for causal sets.

This manuscript is organized as follows. In Section~\ref{sec:kinetic} we solve the
massless swerve equation in an
expanding universe and examine whether classical waves inherit the kinetic law. In
Section
 \ref{GWsignatures} we derive the waveform deformation and provide observational
forecasts for current and future
detectors. In Section~\ref{sec:cst} we investigate wave propagation on sprinkled
causal sets and examine the motional
narrowing regime. Finally, Section~\ref{sec:outlook} is devoted to the conclusions.

%=====================================================================
\section{Massless swerves from particles to waves}
\label{sec:kinetic}

In this section we first investigate the stochastic evolution of massless particles
in an expanding universe.
Then, we examine under which conditions a classical wave inherits the kinetic law of
its quanta, focusing on
the role of the correlation time of the stochastic kicks and on the phenomenon of
motional narrowing.

\subsection{Massless swerves in an expanding universe}
\label{sec:quasifree}

Following \cite{Mentasti:2025cov}, we write the most general Lorentz-invariant
stochastic evolution of a null,
future-directed four-momentum $p^\mu$ as the It\^o equation
\begin{equation}
\dd p^\mu+\Gamma^\mu_{\alpha\beta}p^\alpha p^\beta\,\dd\lambda=\ktwo\,
p^\mu\,\dd\lambda+p^\mu\,\dd W_\lambda,
\label{eq:sde-covariant}
\end{equation}
where $\langle \dd W_\lambda^2\rangle=2\kone\,\dd\lambda$ and $\lambda$ is the affine
parameter. Since the kicks are
parallel to $p^\mu$, the particle remains on the same null geodesic, and only the
normalization of the tangent vector
performs a random walk. In a spatially flat FLRW metric the energy measured by
comoving observers is $E=p^0$ (in this
section we set $c=1$), and $\dd t/\dd\lambda=E$. Hence, Eq.~\eqref{eq:sde-covariant}
becomes
\begin{equation}
\dd E=(\ktwo-HE)\,\dd t+E\,\dd W,\qquad \langle\dd W^2\rangle=\frac{2\kone}{E}\,\dd t
,
\label{eq:sde-E}
\end{equation}
and the energy distribution $\rho(E,t)$ obeys the Fokker-Planck equation
\begin{equation}
\partial_t\rho=-\partial_E\big[(\ktwo-HE)\rho\big]+\partial_E^2\big[\kone E\rho\big].
\label{eq:FP}
\end{equation}
For $H=0$ this coincides with the cosmic-time equation of \cite{Philpott:2008vd},
$\partial_t\rho=-(k_1+k_2)\partial_E\rho+k_1E\,\partial_E^2\rho$, under the
identification $k_1=\kone$ and
$k_2=\ktwo-3\kone$,   which follows directly by comparing
Eq.~\eqref{eq:FP} for $H=0$ with Eq.~(40) of that work. The diffusion constants are
the
same in the two conventions, while the mean drift is $\ktwo$ in the It\^o form
\eqref{eq:sde-covariant} and $k_2+3k_1$ in
the notation of \cite{Philpott:2008vd}. In the following, our forecasts refer to the
convention of
Eq.~\eqref{eq:sde-covariant}, while the photon bounds are used
as order-of-magnitude reference values, taking into account
the above identification of the parameters.

Let us define the comoving energy $u=aE$, with $a_0=1$, and the clock $s(t)=\int^t
a\,\dd t'$. Since $a$ is
deterministic, It\^o's lemma applied to Eq.~\eqref{eq:sde-E} does not produce a
correction term, and we obtain
\begin{equation}
\dd u=\ktwo\,\dd s+\sqrt{2\kone u}\;\dd B_s ,
\label{eq:CIR}
\end{equation}
where $B_s$ is a standard Brownian motion. As we observe, the expansion has
disappeared from the equation.
Equation~\eqref{eq:CIR} describes a Cox-Ingersoll-Ross process without mean
reversion, which is a rescaled squared
Bessel process, namely $u=(\kone/2)Z$, where $\dd Z=\delta\,\dd s+2\sqrt{Z}\,\dd B_s$
and the dimension is
$\delta=2\ktwo/\kone$. Its transition law is a noncentral $\chi^2$ distribution
\cite{Revuz:1999}. Therefore, a quantum
emitted at redshift $z$ with energy $E_e$ is observed today with energy $E_o$
distributed as
\begin{align}
\frac{2E_o}{\kone \Ds}&\sim\chi'^2_{\delta}\!\left(\frac{2E_e}{(1+z)\kone
\Ds}\right),\label{eq:exact}\\
\Ds(z)&\equiv\int_0^z\frac{\dd z'}{(1+z')^2H(z')} .\label{eq:Ds}
\end{align}
The only cosmological input is $\Ds=\int_{t_e}^{t_0}a\,\dd t$, which is the light
travel time weighted by the scale
factor, and at low redshift $\Ds\simeq d_L/c$. The first two moments are
\begin{align}
\langle E_o\rangle&=\frac{E_e}{1+z}+\ktwo \Ds ,\label{eq:mean}\\
\mathrm{Var}(E_o)&=2\kone \Ds\,\frac{E_e}{1+z}+\kone\ktwo \Ds^2 ,\label{eq:var}
\end{align}
while the Laplace transform is
\begin{equation}
\big\langle e^{-\theta E_o}\big\rangle=\big(1+\kone \Ds\theta\big)^{-\delta/2}
\exp\!\Big[-\frac{\theta \bar E}{1+\kone \Ds\theta}\Big],
\label{eq:laplace}
\end{equation}
with $\bar E=E_e/(1+z)$. The energy can reach zero only if $\delta<2$, and then only
after a time of order $\bar E/\kone$.
The law \eqref{eq:exact} requires $\delta\ge0$, namely $\ktwo\ge0$. For a negative
drift the process is a squared Bessel
process of negative dimension \cite{GoingJaeschke:2003}, which is absorbed at zero,
and Eqs.~\eqref{eq:mean} and
\eqref{eq:var} then hold up to corrections of order $e^{-\bar E/\kone\Ds}$. This
plays no role in the perturbative regime
that we consider, namely
\begin{equation}
\epsilon_1\equiv\frac{\kone \Ds}{E_o}\ll1,\qquad \epsilon_2\equiv\frac{\ktwo
\Ds}{E_o}\ll1 .
\label{eq:eps}
\end{equation}
Note that both ratios are invariant under boosts along the ray. Finally, writing
$E=hf$, to
first order in $\epsilon_{1,2}$ each
frequency is shifted and broadened by
\begin{equation}
\Delta f=\frac{\ktwo \Ds}{h},\qquad \sigma_f^2(f)=\frac{2\kone f\,\Ds}{h}.
\label{eq:Df-sigf}
\end{equation}
We mention that the analytical distribution (\ref{eq:exact})
was verified numerically, with a Kolmogorov-Smirnov test yielding $p=0.97$.

Let us now explain why GWs are particularly interesting. According to
Eq.~\eqref{eq:Df-sigf}, the fractional
broadening $\sigma_f/f=\sqrt{2\kone \Ds/(hf)}$ increases as the energy of the quantum
decreases. If gravitons swerved at the photon
bound, $\kone=3\times10^{-44}\,\mathrm{J\,s^{-1}}$, a $50$\,Hz graviton from GW170817
($\Ds=4.4\times10^{15}$\,s) would
acquire $\sigma_f\simeq4\times10^3$\,Hz, while a drift at the photon bound on $\ktwo$
would give
$\Delta f\simeq7\times10^5$\,Hz. In this case the chirp could not have been recovered
by matched filtering. Hence, if
graviton swerves exist, they must be many orders of magnitude weaker than what the
photon bounds allow. In order to make this statement quantitative, we need to know
how a classical wave responds to swerving
quanta.

\subsection{From individual gravitons to classical waves}
\label{sec:field}

Let us consider a GW in the geometric-optics regime,
\begin{equation}
h_{\mu\nu}=\mathrm{Re}\big[\mathcal{A}\,e_{\mu\nu}\,e^{iS}\big],\qquad
k_\mu=\partial_\mu S,\quad k^\mu k_\mu=0,
\label{eq:eikonal}
\end{equation}
with $k^\nu\nabla_\nu k^\mu=0$, so that $S$ is constant along each ray.
A detector records the phase carried from the source,
$h(t_o)\propto\cos S_e(t_o-T)$, where $T$ is the travel time, which is not
changed by swerves.

A swerve multiplies the null tangent by a positive factor,
$k^\mu\to\Omega\,k^\mu$, and leaves the ray unchanged.
The swerved field is still a wave of the form \eqref{eq:eikonal} only if
the new wavevector is again a gradient, namely if
$\dd(\Omega\,\dd S)=\dd\Omega\wedge\dd S=0$.

\medskip\noindent\emph{Lemma (eikonal consistency).}
A swerve that is compatible with the eikonal form is constant on
wavefronts, $\Omega=\Omega(S)$. Its effect is a monotonic
reparametrization of the phase, $S\mapsto g(S)$ with $g'=\Omega$, and thus
\begin{equation}
h_{\rm obs}(t)\propto\cos g\big(S_e(t-T)\big).
\label{eq:reparam}
\end{equation}
The Lemma refers to the net map between the wave zone of the source and
the neighborhood of the detector. Indeed, $\Omega=\Omega(S)$ implies
$k^\mu\partial_\mu\Omega=0$, and thus a kick that accumulates along the
ray cannot have the eikonal form while it acts. What is required is only
that the field is of the form \eqref{eq:eikonal} at emission and at
reception, with the same rays and the same arrival times.

\medskip\noindent\emph{Corollary (uniform kicks are degenerate).}
If $\Omega$ takes the same value on every wavefront, then $g$ is linear
and $f_{\rm obs}(t)=\Omega f(t-T)$. This is not a redshift, since the
time is not dilated. In the stationary phase approximation, a kick $\delta
F=(\Omega-1)f$ gives
$\delta\Psi=\tfrac{1}{16}(\Omega-1)(\pi\mathcal{M}f)^{-5/3}$,
which has the frequency dependence of the Newtonian term and is
absorbed by the shift
$\delta\mathcal{M}/\mathcal{M}=-\tfrac85(\Omega-1)$ of the chirp
mass. The degeneracy is broken only at relative 1PN order, where it
is partly absorbed by the mass ratio.

\medskip
Therefore, whatever can be observed must arise from the dependence of
$\Omega$ on the wavefront label $S$. In a chirp $S$ is a monotonic
function of the instantaneous frequency. Since the small parameters
$\epsilon_{1,2}\propto\kappa \Ds/E$ of Eq.~\eqref{eq:eps} are invariant
under boosts, the relative kick has to depend on frequency.

A resolved GW is a coherent state with a huge occupation number $N$.
Within the swerve framework, each graviton evolves under a completely
positive channel $\Phi_t$ whose diagonal in the energy basis is the
kinetic law \eqref{eq:FP}, and the dynamics of the field is quasi-free.
Either a single random unitary $U$ acts on all quanta, which
corresponds to a common classical noise with
$\Phi_t(\cdot)=\mathbb{E}[U\cdot U^\dagger]$, or each quantum evolves
independently under $\Phi_t$. In both cases the one-particle density
matrix $\gamma_{\omega\omega'}=\langle
a^\dagger_{\omega'}a_\omega\rangle$ evolves linearly and exactly as
\begin{equation}
\gamma_t=\Phi_t(\gamma_0).
\label{eq:gamma}
\end{equation}
For a coherent state with amplitudes $\alpha_\omega$ we have
$\gamma_{0,\omega\omega'}=\alpha_\omega\alpha^*_{\omega'}$, with
$\mathrm{Tr}\,\gamma_0=N$.
Hence, the ensemble-averaged power spectrum of the received wave,
$\langle|\tilde h(\omega)|^2\rangle\propto\gamma_{t,\omega\omega}$,
is $N$ times the energy distribution of a single graviton derived
in Section~\ref{sec:quasifree}, and nothing is suppressed by $1/N$.

\medskip\noindent\emph{Proposition 1 (inheritance of the spectrum).}
For any quasi-free realization of the swerve, the ensemble-averaged
spectrum of a classical GW obeys the kinetic law of a single graviton.

\medskip
For causal sets the natural realization is the common one, since the
kicks arise from the single quenched causal set through which the
entire wave packet travels. Hence, every event is a single coherent
realization $U|\alpha\rangle$ of a classical wave. What remains to be
determined is how $U$ changes across the wave packet, from one
wavefront to the next.

\subsection{Spectral consistency and motional narrowing}
\label{sec:kubo}
\label{sec:open}

According to the Lemma of the previous subsection, each realization modulates the
instantaneous frequency,
$2\pi f_{\rm obs}(t)=2\pi f(t)+\delta\omega(t)$, where $\delta\omega$ is a stationary
process in arrival time with rms amplitude $\Delta$ and correlation time $\tau_c$.
This is the stochastic line shape problem of Kubo and Anderson
\cite{Kubo:1954,Anderson:1954}. The second moment of the received line equals
$\Delta^2$ for any $\tau_c$, and therefore the variance \eqref{eq:var} fixes
only $\Delta=2\pi\sigma_f$. The shape of the line depends on the Kubo number
$K\equiv\Delta\tau_c$. When $K\gg1$ the noise is quasi-static and the line
follows the distribution of $\delta\omega$. On the other hand, when $K\ll1$,
motional narrowing compresses the line into a Lorentzian core of width
$\Delta K\ll\Delta$, and the second moment is carried by distant wings at
$|\delta\omega|\sim\tau_c^{-1}$.

\begin{figure}[ht!]
\includegraphics[width=0.5\textwidth]{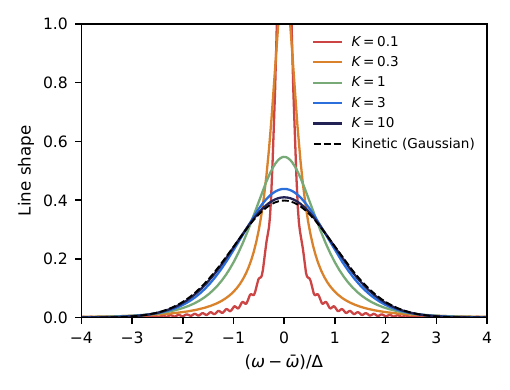}
\caption{{\it{Line shapes for Ornstein-Uhlenbeck frequency noise with rms amplitude
$\Delta$ and Kubo number $K=\Delta\tau_c$, compared with the kinetic (Gaussian)
distribution. All curves have the same second moment $\Delta^2$.
The kinetic law is approximately reproduced for $K\gtrsim3$.}}}
\label{fig:kubo}
\end{figure}

Proposition 1 requires the line to coincide with the nearly Gaussian kinetic
distribution \eqref{eq:exact} in the regime \eqref{eq:eps}.
In Fig.~\ref{fig:kubo} we present the line shapes for Ornstein-Uhlenbeck
frequency noise.  As we observe, for small $K$ the line is significantly
narrower than the kinetic distribution, while for increasing $K$ it
approaches the latter.

\medskip\noindent\emph{Proposition 2 (quasi-static limit).}
For the noise model considered here, a field-level swerve approximately
reproduces the kinetic law only if $K\gtrsim3$, namely
$\tau_c\gtrsim3/(2\pi\sigma_f)$.
\medskip

Proposition 2 bounds the correlation time from below, but it does not by itself
make the noise static over a signal of in-band duration $T$. We first consider
the limit $\tau_c\gg T$, in which the noise is static over the signal and one
random number per ray is sufficient. To first order in $\epsilon_{1,2}$,
the observed instantaneous frequency is then given by the
\emph{coherent stochastic frequency map}
\begin{equation}
f_{\rm obs}=F(f)\equiv f+\Delta f+\sigma_f(f)\,\xi ,
\qquad \xi\sim\mathcal{N}(0,1),
\label{eq:map}
\end{equation}
with $\Delta f$ and $\sigma_f$ given by Eq.~\eqref{eq:Df-sigf}.
The common noise flow of Eq.~\eqref{eq:CIR}, driven by a single Brownian path,
has exactly this form at leading order. It satisfies the Lemma and reproduces
the kinetic statistics for every mode. In other words, the swerve changes
the parametrization of the chirp but it does not destroy its coherence.
The validity of the static template is examined in Appendix~\ref{app:static},
while in Section~\ref{sec:tauc} we show that the static forecasts are
conservative within the kinetic regime.

Propositions 1 and 2 reduce the question of inheritance to two possibilities.

\begin{table*}[t]
\caption{Fisher forecasts ($1\sigma$, in J\,s$^{-1}$) for graviton swerves in the
static limit, based on the coherent
stochastic frequency map \eqref{eq:map} with $\Delta f$ and $p$ fitted together. The
templates are inspiral TaylorF2
waveforms and the masses are in the detector frame. The last chirping source is
followed by
LISA during the four years before its merger. The swerve time is
$\tau_\kappa=(\hbar/\kone)^{1/2}$. In the last two
columns, marked by $(\beta)$, the 1.5PN spin-orbit parameter $\beta$ is added to the
template and marginalized without a
prior.
For comparison, the CMB bounds for photons
\cite{Philpott:2008vd} correspond to reference values of order
$\kone\sim3\times10^{-44}$ and
$|\ktwo|\sim10^{-43}\,\mathrm{J\,s^{-1}}$
($\tau_\kappa\sim0.7$\,d), as discussed in Section \ref{sec:quasifree}. }
\label{tab:bounds}
\begin{ruledtabular}
\begin{tabular}{lcccccccc}
Source & Detector & $z$ & $\rho$ & band [Hz] & $\kone$ \;($\tau_\kappa$) & $|\ktwo|$
& $\kone^{(\beta)}$ & $|\ktwo|^{(\beta)}$ \\
\hline
GW170817-like BNS & aLIGO & 0.0098 & 32 & 20 to 1600 & $2\times10^{-53}$ \;($70$\,yr)
& $7\times10^{-51}$ & $8\times10^{-52}$ & $3\times10^{-50}$\\
GW150914-like BBH & aLIGO & 0.09 & 24 & 20 to 61 & $2\times10^{-46}$ \;(0.03\,yr) &
$5\times10^{-48}$ & $7\times10^{-44}$ & $7\times10^{-47}$\\
BNS & ET & 0.1 & 150 & 2 to 1400 & $1.5\times10^{-59}$ \;($9\times10^4$\,yr) &
$8\times10^{-55}$ & $2\times10^{-58}$ & $2\times10^{-54}$\\
BNS & ET & 1 & 15 & 2 to 790 & $3\times10^{-57}$ \;($6\times10^3$\,yr) &
$5\times10^{-54}$ & $4\times10^{-56}$ & $1\times10^{-53}$\\
MBHB $2\times10^6M_\odot$ & LISA & 3 & 300 & $10^{-5}$ to $6\times10^{-4}$ &
$8\times10^{-60}$ \;($1\times10^5$\,yr) & $6\times10^{-58}$ & $2\times10^{-58}$ &
$2\times10^{-57}$\\
MBHB $2\times10^5M_\odot$ & LISA & 1 & 300 & $7\times10^{-5}$ to $10^{-2}$ &
$9\times10^{-62}$ \;($1\times10^6$\,yr) & $2\times10^{-58}$ & $2\times10^{-60}$ &
$6\times10^{-58}$\\
GW150914-like BBH, 4\,yr & LISA & 0.09 & 8 & 0.016 to 0.1 & $2\times10^{-61}$
\;($7\times10^5$\,yr) & $3\times10^{-57}$ & $4\times10^{-58}$ & $1\times10^{-55}$\\
CW, 16\,yr & PTA & & & $\sim10^{-8}$ & degenerate & degenerate & & \\
\end{tabular}
\end{ruledtabular}
\end{table*}

(i) If the swerve law \eqref{eq:FP} holds for the field, the noise is
quasi-static, and resolved GWs constrain $\kappa_{1,2}$ through
Eq.~\eqref{eq:map} in the static limit, with the forecasts of
Section~\ref{sec:forecast}.

(ii) If the kicks lose their correlation over microscopic times, $K\ll1$,
the kinetic law does not describe fields, and what replaces it depends
on the low-frequency content of the noise.

(ii\,a) If the frequency noise has a nonzero spectral density at zero
frequency, as in the Ornstein-Uhlenbeck model, the phase performs a random
walk, with diffusion rate $D_\phi=2\Delta^2\tau_c$, a phenomenology of the
type parametrized in \cite{Cang:2025dec}. GWs constrain $D_\phi$ through
$\rho^2D_\phi T\lesssim1$, which for GW170817 gives
$D_\phi\lesssim10^{-5}\,\mathrm{s^{-1}}$.

(ii\,b) If instead the phase error itself is stationary in arrival time,
with variance $\sigma_\phi^2$ and correlation function
$\sigma_\phi^2c(t/\tau_c)$, then $\delta\omega=\dd\delta\phi/\dd t$
has no power at zero frequency and $D_\phi=0$. For Gaussian noise the
coherence function is
$I(t)=\exp\{-\sigma_\phi^2[1-c(t/\tau_c)]\}$, which tends to
$e^{-\sigma_\phi^2}$ and not to zero. Hence, the carrier remains sharp,
and a detector with bandwidth $f\ll\tau_c^{-1}$ records the coherent
amplitude
\begin{equation}
A_{\rm obs}=A\,e^{-\sigma_\phi^2/2},
\label{eq:DW}
\end{equation}
with a residual phase variance of order $\sigma_\phi^2f\tau_c$.
The factor \eqref{eq:DW} is the analogue of the Debye-Waller factor.
For a standard siren with an electromagnetic counterpart it gives
$d_L^{\rm GW}/d_L^{\rm EM}=e^{\sigma_\phi^2/2}$, which for GW170817
implies $\sigma_\phi^2\lesssim0.3$ at the $1\sigma$ level
\cite{LIGOScientific:2017vwq,Cantiello:2018ffy}.

In both cases (ii\,a) and (ii\,b), the CMB bound derived from the kinetic law
does not apply in its published form. As we will show in
Sections~\ref{sec:cst2d} and~\ref{sec:cst4d}, the numerical tests on sprinkled
causal sets give $\tau_c$ of order $\ell_k$, and
$\tau_c\simeq0.9\,\ell^2/D$ for the link propagator, with phase errors
that are stationary across wavefronts at a given depth. Hence, the causal
set propagation laws examined here belong to case (ii\,b).

Finally, we mention that, in terms of angular frequency, $\kappa_{1,2}$
enter only through $\nu_{1,2}=\kappa_{1,2}/\hbar$, which makes
$\tau_\kappa\equiv(\hbar/\kappa)^{1/2}$ the natural swerve time.

\begin{figure*}[t]
\includegraphics[width=0.85\textwidth]{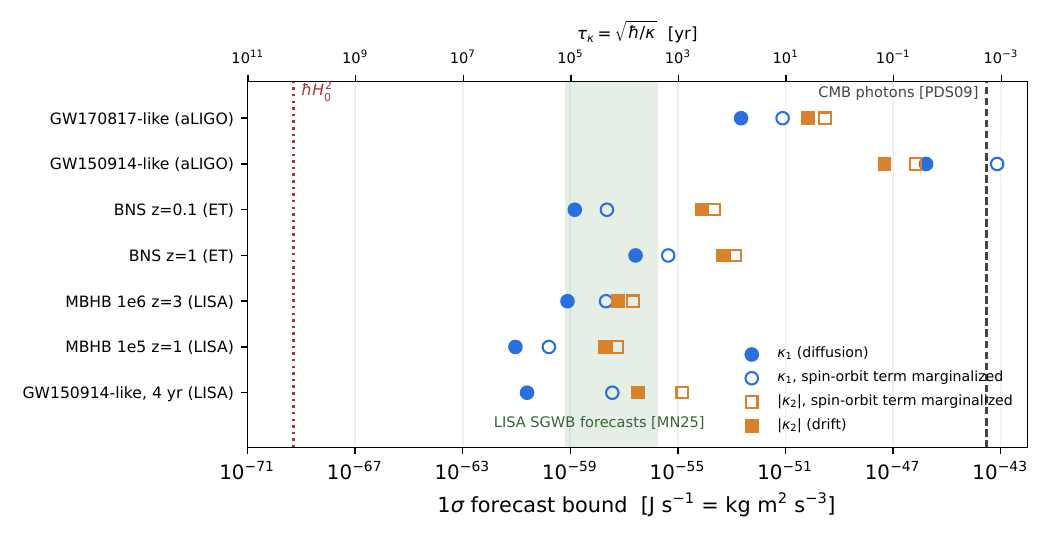}
\caption{{\it{Forecast $1\sigma$ sensitivity to graviton swerves in the static limit.
Circles show the diffusion constant
$\kone$ and squares the drift $|\ktwo|$, for the 1.5PN template without spins
(filled) and with the spin-orbit parameter
marginalized (open). The dashed line is the CMB bound for photons
\cite{Philpott:2008vd}, the shaded band the LISA forecasts from
the stochastic background \cite{Mentasti:2025cov}, and the dotted line the infrared
benchmark $\hbar H_0^2$. The upper axis
gives the swerve time $\tau_\kappa=(\hbar/\kappa)^{1/2}$.}}}
\label{fig:bounds}
\end{figure*}

%=====================================================================
\section{Gravitational-wave signatures and observational forecasts}
\label{GWsignatures}

Having established the conditions under which a classical wave inherits the kinetic
law of its quanta, we now
investigate the resulting deformation of gravitational-wave signals. In particular,
we derive the corresponding ppE
corrections and we provide forecasts for the sensitivity of current and future
detectors, considering both static noise
and noise with a finite correlation time.

\subsection{Waveform deformation and observational signatures}
\label{sec:waveform}

A wavefront emitted when the source frequency was $f_e$, arrives at the same time
as it would without swerves, but with frequency $F(f_e)$. In the stationary phase
approximation (SPA) we have
$\tilde h(f)=A(f)e^{i\Psi(f)}$ with $\Psi'(f)=2\pi t(f)$, and the observed
time-frequency relation is
$t_{\rm obs}(f)=t_e\big(F^{-1}(f)\big)$. We write $t_e(f)=t_c-\tau(f)$, where $\tau$
is the time to coalescence, with
$\tau'=-\tfrac{8}{3}\tau/f$ at leading order. Thus, we find
\begin{equation}
\delta\Psi'(f)=-2\pi\,t_e'(f)\,\delta F(f)=-\frac{16\pi}{3}\frac{\tau(f)}{f}\,\delta
F(f),
\end{equation}
where $\delta F=\Delta f+\sigma_f\xi$. Using
$\tau(f)=\tfrac{5}{256}\mathcal{M}^{-5/3}(\pi f)^{-8/3}$, where $\mathcal{M}$
is the redshifted chirp mass and $G=c=1$, and integrating, we obtain
\begin{equation}
\delta\Psi(f)=2\pi\,\Delta f\,\tau(f)+\frac{32\pi}{13}\,\sigma_f(f)\,\xi\,\tau(f),
\label{eq:dPsi}
\end{equation}
up to terms linear in $f$ that are absorbed into $t_c$ and $\phi_c$.
Each term is the product of a frequency error and the time to coalescence.
The fractional corrections to the amplitude are of order
$|\delta F|/f$, and are thus subdominant to the phase corrections
in the regime $f\tau\gg1$.
 We verified Eq.~\eqref{eq:dPsi} with a time-domain  binary neutron star (BNS)
chirp calculation,
obtaining an rms residual of $4\times10^{-3}$\,rad for a phase deformation
of about $10$\,rad.

Defining $u=(\pi\mathcal{M}f)^{1/3}$, Eq.~\eqref{eq:dPsi} takes the form
$\delta\Psi=\beta_{-8}u^{-8}+\beta_{-13/2}u^{-13/2}$, where
\begin{equation}
\beta_{-8}=\frac{5\pi}{128}\,\mathcal{M}\,\Delta f,\qquad
\beta_{-13/2}=\frac{5\sqrt{\pi}}{104}\,\sqrt{\mathcal{M}}\,
\sqrt{\frac{2\kone \Ds}{h}}\;\xi .
\label{eq:ppE}
\end{equation}
These are ppE corrections \cite{Yunes:2009ke} at relative orders $-1.5$PN and
$-0.75$PN. More generally, a kick $\delta F\propto f^{n}$ gives
$\delta\Psi\propto f^{\,n-8/3}$, namely the ppE exponent $b=3n-8$, and thus
the two exponents are fixed by the kinetic law ($n=0$ for the drift and
$n=1/2$ for the diffusion), while $n=1$ is the uniform kick of
Section~\ref{sec:field}, which is degenerate with the chirp mass ($b=-5$).
Since neither of them is the $-1$PN dipole term that is usually tested,
the existing catalogues need to be reanalyzed with these exponents.

For the images of a strongly lensed source \cite{Ezquiaga:2020gdt}, the values of
$\Ds$ differ by a negligible amount, and hence the drift term is the same
for all images. If the noise decorrelates over the separation of the images,
the diffusion term carries independent $\xi_1$ and $\xi_2$, and we obtain
\begin{equation}
\beta^{(1)}_{-13/2}-\beta^{(2)}_{-13/2}=
\frac{5\sqrt{\pi}}{104}\sqrt{\mathcal{M}}
\sqrt{\frac{2\kone \Ds}{h}}\,(\xi_1-\xi_2).
\label{eq:lens}
\end{equation}
A deviation from GR at the source cancels in this difference. Therefore,
its variance over a population of lensed pairs measures $\kone$ directly.
More generally, if the two images arrive with a time delay $\Delta t_l$
and the noise has the correlation function $c(t/\tau_c)$ in arrival time,
the variance of the difference \eqref{eq:lens} is proportional to
$2[1-c(\Delta t_l/\tau_c)]$. Since the observed delays range from minutes
to months, lensed pairs measure $\tau_c$ itself, provided that the noise
is also correlated over the transverse separation of the two rays.
In the strictly static limit the two images carry the same deformation,
and the difference vanishes.

\subsection{Forecasts for current and future detectors}
\label{sec:forecast}

We use the Fisher matrix $\Gamma_{ij}=4\,\mathrm{Re}\int\dd f\,\partial_i\tilde
h\,\partial_j\tilde h^*/S_n(f)$
\cite{Cutler:1994ys} with inspiral TaylorF2 templates at 1.5PN order and parameters
$\{\ln A,t_c,\phi_c,\ln\mathcal{M},\ln\eta,\Delta f,p\}$, where
$p\equiv\xi\sqrt{2\kone \Ds/h}$. For the noise we use the
Advanced LIGO design fit of \cite{Ajith:2011ec}, the ET-B fit of
\cite{Mishra:2010tp}, and the sky-averaged LISA curve of
\cite{Robson:2018ifk} without confusion noise. Every source is normalized to a
fiducial signal-to-noise ratio $\rho$ (see Table~\ref{tab:bounds}).
We quote $1\sigma$ errors marginalized over all other parameters, with
$\Delta f$ and $p$ fitted together, and we convert them using
$\ktwo=h\sigma_{\Delta f}/\Ds$ and
$\kone=h\sigma_p^2/(2\Ds)$, with $|\xi|=1$. These are the sensitivities in the static
limit $\tau_c\gg T$.

The two swerve terms are smooth functions of the frequency, and they are nearly
degenerate with the GR parameters and with each other. Hence, the Fisher matrix
is badly conditioned, and finite-difference derivatives can lead to bounds that
are wrong by up to three orders of magnitude. We use analytic derivatives
of the phase for all parameters, and we obtain the marginalized errors from a
QR factorization of the weighted design matrix. We verified the results with
an inversion of $\Gamma$ in 60-digit arithmetic, which agrees to twelve digits,
while a tenfold refinement of the frequency grid changes them by less than $1\%$.

The forecasts are given in Table~\ref{tab:bounds} and in Fig.~\ref{fig:bounds}. They
apply to swerve phenomenology, namely to case (i) of Section~\ref{sec:open},
while causal sets themselves belong to case (ii), as we show in
Section~\ref{sec:cst}. We make the following four remarks.

Firstly, existing data would already be informative. A BNS similar to GW170817 is
sensitive to $\kone\sim2\times10^{-53}$ and
$|\ktwo|\sim7\times10^{-51}\,\mathrm{J\,s^{-1}}$, namely about nine and seven
orders of magnitude below the CMB bounds for photons. The two swerve terms are
strongly anticorrelated, with a correlation coefficient between $-0.990$ and
$-0.9996$ for all the chirping sources of Table~\ref{tab:bounds} except the last one.
If only one of them is present, the sensitivities of the same event improve to
$\kone\sim10^{-55}$ and $|\ktwo|\sim5\times10^{-52}\,\mathrm{J\,s^{-1}}$.
On the other hand, short binary black hole (BBH) inspirals such as GW150914
give much weaker bounds, since over a few cycles in band the diffusion term
is degenerate with the intrinsic parameters.

\begin{figure*}[t]
\includegraphics[width=0.9\textwidth]{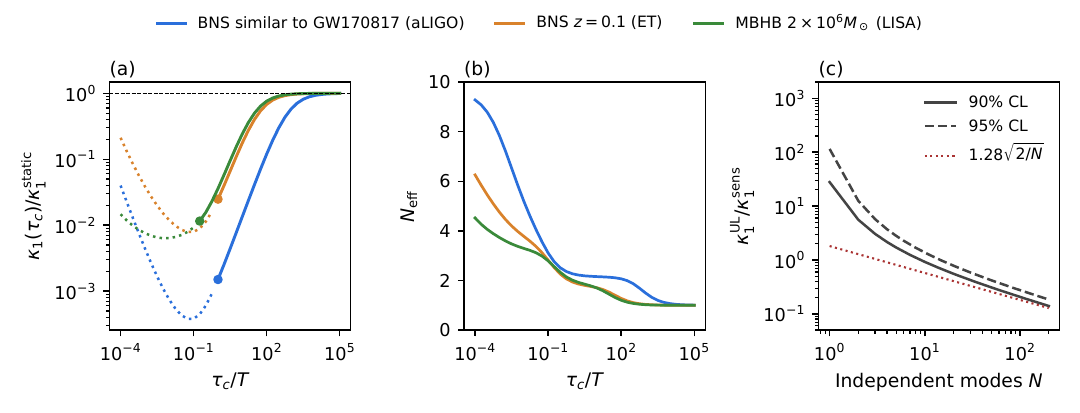}
\caption{{\it{Sensitivity to $\kone$ for a finite correlation time $\tau_c$ of the
frequency noise. (a) Sensitivity defined by
$\rho_{\rm res}^2=1$ in Eq.~\eqref{eq:rhores}, in units of its static limit
(Table~\ref{tab:bounds}), as a function of
$\tau_c$ in units of the in-band duration $T$. The lines are solid where the Kubo
number at the lower edge of the band
satisfies $K\ge3$ and dotted otherwise, and the dots mark $K=3$. (b) Number of
independent noise modes resolved by one
event. (c) Ratio of the upper limit on $\kone$ from $N$ independent modes with null
results to the sensitivity of a
single mode.}}}
\label{fig:tauc}
\end{figure*}

Secondly, the frequency band is important. Ignoring degeneracies, the bounds scale as
\begin{align}
\kone&\sim\frac{h}{2\Ds f_\star}\Big(\frac{13}{32\pi\rho\,\tau_\star}\Big)^{2},\qquad
|\ktwo|\sim\frac{h}{2\pi\rho\,\tau_\star \Ds},
\label{eq:scaling}
\end{align}
where $f_\star$ is the frequency that dominates the signal-to-noise ratio and
$\tau_\star$ is the time spent in band above it. The sensitivity grows as
$f_\star\tau_\star^2\propto\mathcal{M}^{-10/3}f_\star^{-13/3}$, which favors long
chirps at low frequencies. Compared to the current ground-based detectors,
ET gains six orders of magnitude in $\kone$ and four in $|\ktwo|$.
Additionally, massive black hole binaries observed by LISA reach
$\kone\sim10^{-61}$ and $|\ktwo|\sim10^{-58}\,\mathrm{J\,s^{-1}}$.

Thirdly, the signal must chirp. For a monochromatic source the deformation
\eqref{eq:dPsi} is absorbed into the unknown frequency of the source and its
derivative. Hence, continuous waves in pulsar timing arrays cannot constrain
either $\Delta f$ or the diffusion term, and in that band the stochastic
background remains the only channel \cite{Mentasti:2025cov}.
A stellar-mass BBH observed by LISA during the four years before its merger
sweeps from $16$ to $100$\,mHz over more than $10^6$ cycles, and although its
signal-to-noise ratio is only $\rho\simeq8$ it is formally as sensitive as
the massive binaries. Nevertheless, this is the least robust entry of
Table~\ref{tab:bounds}, since only a fraction $3\times10^{-4}$ of the diffusion
template is orthogonal to the GR parameters.

Fourthly, the forecasts depend on the number of GR parameters with which the swerve
terms can be confused. We added to the template the 1.5PN spin-orbit parameter
$\beta$ \cite{Cutler:1994ys} and we marginalized over it without a prior
(last two columns of Table~\ref{tab:bounds} and open symbols in
Fig.~\ref{fig:bounds}).
For the long chirps the sensitivity to $\kone$ weakens by a factor of $15$ to $35$
and that to $|\ktwo|$ by a factor of $3$ to $4$, while for the two sources similar
to GW150914 the loss is two to three orders of magnitude in $\kone$.
Adding a 2PN parameter costs roughly another order of magnitude in $\kone$.
However, the marginalization without a prior is pessimistic, since
$|\beta|\lesssim9.4$ for any binary and $|\beta|\lesssim0.5$ for neutron stars
with dimensionless spins below $0.05$. With Gaussian priors of width
$\sigma_\beta=1$ or $0.2$ the forecasts without spins are largely recovered.
The exception is the nearby BNS of ET, for which a loss of a factor of $9$
in $\kone$ remains for $\sigma_\beta=0.2$. Hence, the first pair of columns
of Table~\ref{tab:bounds} is somewhat optimistic and the second one is conservative.
Since the swerve terms enter at negative PN orders, where GR with quasi-circular
orbits has no free parameter, they remain measurable in every case.

\subsection{Finite correlation times and swerve scales}
\label{sec:tauc}

The forecasts of Table~\ref{tab:bounds} assume that the noise is static
over the signal duration. For finite correlation times we write
$\delta f(t)=\sigma_f(f(t))x(t)$, where $x(t)$ is an Ornstein-Uhlenbeck
process in arrival time with unit variance and correlation time $\tau_c$.
In the stationary phase approximation the phase perturbation
$\delta\Psi(f)=-\delta\phi(t(f))$, with
$\delta\phi(t)=2\pi\int^t\delta f(t')\dd t'$, is a Gaussian process
with covariance
\begin{equation}
C(f,f')=4\pi^2
\int^{t(f)}\dd t_1\int^{t(f')}\dd t_2\,
\sigma_f(t_1)\sigma_f(t_2)e^{-|t_1-t_2|/\tau_c}.
\label{eq:Ctauc}
\end{equation}
In the static limit this reduces to $C=gg^T$, where $g$ is the
diffusion term of Eq.~(18) with $\xi=1$, up to terms absorbed
into $t_c$ and $\phi_c$.

We quantify the sensitivity to this stochastic deformation through
the expected squared signal-to-noise ratio of the residual phase
after marginalizing over the GR parameters and the drift, namely
\begin{equation}
\rho_{\rm res}^2={\rm Tr}(W_\perp C),\qquad
W_\perp=W-WD(D^TWD)^{-1}D^TW,
\label{eq:rhores}
\end{equation}
where $W={\rm diag}(4|\tilde h|^2\dd f/S_n)$ and the columns
of $D$ are the phase derivatives with respect to
$t_c$, $\phi_c$, $\ln\mathcal{M}$, $\ln\eta$ and $\Delta f$.
The sensitivity is defined by $\rho_{\rm res}^2=1$.
Moreover, the effective number of independent noise modes is
$N_{\rm eff}=({\rm Tr}M)^2/{\rm Tr}(M^2)$, with $M=W_\perp C$.
We verified the covariance calculation against the static Fisher
forecasts to better than $1\%$ and against Monte Carlo realizations
within their statistical uncertainty of $5$-$10\%$. Finally, numerical details are
provided in Appendix   \ref{app:numerics}.

As we observe in Fig. \ref{fig:tauc}(a), at $\tau_c=T$ the sensitivity to $\kone$
improves relative to the static limit by factors of 670, 40 and 28
for the GW170817-like BNS, the ET BNS at $z=0.1$ and the
$2\times10^6 M_\odot$ LISA binary, respectively.
This arises because time-dependent noise is less degenerate with
the GR parameters and the drift than the static deformation.
For $\tau_c\ll T$ the noise averages out, and the sensitivity
degrades as $\tau_c^{-1}$.

Nevertheless, the kinetic swerve interpretation requires
$K=2\pi\sigma_f(f_{\rm low})\tau_c\gtrsim3$, which along the
sensitivity curves corresponds to $\tau_c\gtrsim T$ for the
two BNSs and $\tau_c\gtrsim0.2T$ for the massive binary.
Therefore, within the regime of validity of Proposition 2,
the sensitivities to $\kone$ range from $3\times10^{-56}$ to
$2\times10^{-53}$ for LIGO, from $4\times10^{-61}$ to
$1.5\times10^{-59}$ for ET, and from $10^{-61}$ to
$8\times10^{-60}\,\mathrm{J\,s^{-1}}$ for LISA.
The static forecasts are thus conservative within this regime.
Additionally, as shown in Fig. \ref{fig:tauc}(b), a single event resolves
approximately two independent noise modes near the lower end
of this regime, while $N_{\rm eff}$ approaches unity in the
static limit.

Since $\kone$ controls a variance, the above sensitivities
should be distinguished from statistical upper limits.
For $N$ independent modes of equal weight and data typical
of pure noise, the median expected upper limit at confidence
level CL satisfies
$\kone^{\rm UL}/\kone^{\rm sens}
=\chi^2_{N,0.5}/\chi^2_{N,1-{\rm CL}}-1$,
where $\chi^2_{N,q}$ is the $q$-quantile of the $\chi^2$
distribution with $N$ degrees of freedom.
As we observe in Fig. \ref{fig:tauc}(c), at $90\%$ confidence this ratio
decreases from 28 for $N=1$ to 1.7 for $N=5$ and 0.9 for
$N=10$, approaching $1.28\sqrt{2/N}$ at large $N$.
Hence, approximately ten independent events of comparable
quality yield an upper limit comparable to the single-event
sensitivity. The deterministic drift term is unaffected by
this stochastic limitation.

Finally, in the absence of first-principles predictions for
$\kone$ and $\ktwo$, it is convenient to express their
sensitivities in terms of the swerve time
$\tau_\kappa=(\hbar/\kappa)^{1/2}$, shown in the upper axis of  Fig.
\ref{fig:bounds}.
A Planckian swerve would correspond to
$\kappa\sim10^{52}\,\mathrm{J\,s^{-1}}$, exceeding the
CMB bound by approximately 96 orders of magnitude.
The photon bound corresponds to $\tau_\kappa\gtrsim0.7$ days,
while resolved GWs could probe swerve times of order $10^2$ yr
with current detectors and $10^5$-$10^6$ yr with ET and LISA.
Nevertheless, the infrared benchmark $\kappa\sim\hbar H_0^2$
remains beyond reach by approximately eight orders of magnitude.
If the swerve parameters are universal among massless species
and the kinetic law is inherited by coherent fields, resolved
GWs could provide the strongest constraints on massless swerves.

%=====================================================================
\section{Wave propagation on causal sets}
\label{sec:cst}

As we showed above, Propositions 1 and 2 reduce the question of whether resolved GWs
can detect causal set discreteness
to a single quantity, namely the correlation time $\tau_c$ of the kicks across
wavefronts, which has to be compared with
$1/\Delta$. If $K=\Delta\tau_c\gtrsim3$, the bounds of Table~\ref{tab:bounds} apply
to causal sets.  If $K\ll1$, the observable signatures are subject to motional
narrowing, and the analyses for photons and gravitons must both
be reconsidered at the field level. In this section we calculate $\tau_c$ on
sprinkled causal sets.

\begin{figure}[ht!]
\includegraphics[width=\columnwidth]{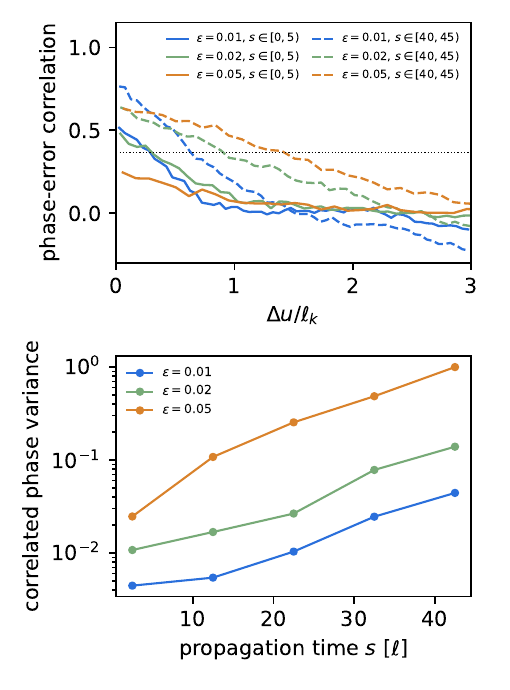}
\caption{{\it{Wave propagation on sprinkled causal sets in $1+1$ dimensions with the
smeared retarded d'Alembertian
\eqref{eq:BD2}. Top: correlation of the phase error across wavefronts as a function
of the separation $\Delta u$ in units
of the nonlocality scale $\ell_k$, early (solid) and late (dashed) in the
propagation. Bottom: correlated phase variance,
averaged over bins of $8\,\ell$ in $u$, as a function of propagation time. Four
sprinklings per case,
$N\simeq1.4\times10^4$.}}}
\label{fig:cst2d}
\end{figure}

\begin{figure*}[t]
\includegraphics[width=0.95\textwidth]{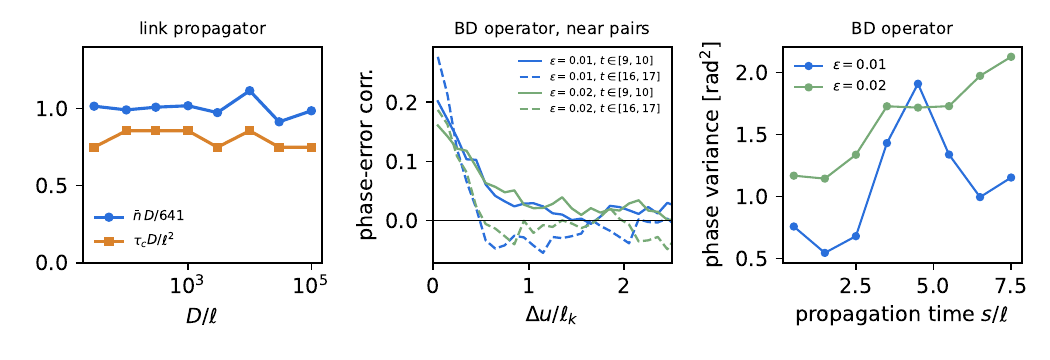}
\caption{{\it{Propagation on causal sets in $3+1$ dimensions. Left: link propagator.
Normalized mean number of links per observer
$\bar n D/641$ and normalized retarded-time correlation length
$\tau_cD/\ell^2$, for $D$ between $30$ and $10^5\,\ell$.  Middle: Benincasa-Dowker
operator.
Correlation of the phase error between
elements that are close in the transverse directions, as a function of the wavefront
separation $\Delta u$ in units of
$\ell_k$, early (solid) and late (dashed) in the evolution. Right: phase error
variance as a function of propagation time.}}}
\label{fig:cst4d}
\end{figure*}

\subsection{Tests in two spacetime dimensions}
\label{sec:cst2d}

We propagated a right-moving plane wave on sprinkled causal sets, using the smeared
retarded causal set d'Alembertian in two dimensions
\cite{Sorkin:2007qi,Aslanbeigi:2014zva},
\begin{equation}
B_\epsilon\phi(x)=\frac{4\epsilon}{\ell^2}\Big[-\tfrac12\phi(x)+\epsilon\sum_{y\prec
x}f\big(n(x,y),\epsilon\big)\phi(y)\Big],
\label{eq:BD2}
\end{equation}
where $f(n,\epsilon)=(1-\epsilon)^n\big[1-\tfrac{2\epsilon
n}{1-\epsilon}+\tfrac{\epsilon^2n(n-1)}{2(1-\epsilon)^2}\big]$,
$n(x,y)$ is the number of elements strictly between $y$ and $x$, and
$\ell_k=\ell/\sqrt\epsilon$ is the nonlocality scale.
We solved the equation $B_\epsilon\phi=0$ in retarded order on a spatial cylinder
of circumference $170\,\ell$ for a time of $85\,\ell$ ($N\simeq1.4\times10^4$
elements).
The exact wave $e^{ik(t-x)}$ with $2\pi/k=85\,\ell$ was imposed for $t<35\,\ell$,
using four sprinklings for each value of $\epsilon$. The cosine and sine solutions
on the same causal set give the complex field, and hence the phase error
$\delta\phi$ at every element. Finally, in Fig.~\ref{fig:cst2d} we summarize the
results for
$\epsilon=0.01$, $0.02$ and $0.05$, namely for $\ell_k\simeq10$, $7$ and $4.5\,\ell$.

Firstly, the amplitude of the ensemble-averaged wave remains within $18\%$
of the continuum value for $\epsilon\le0.02$ and within $30\%$ for $\epsilon=0.05$
at the latest times, while its phase remains within $0.22$\,rad.

Secondly, the fluctuations are local in $u=t-x$. Roughly half of the phase variance
of a single element is uncorrelated noise, while the remaining part is correlated
across wavefronts over $\Delta u\simeq(0.1$ to $0.3)\,\ell_k$ at early times,
and over $6$ to $7\,\ell$, or $0.7$ to $1.5\,\ell_k$, after $45\,\ell$ of
propagation (Fig.~\ref{fig:cst2d}, top panel). Hence, the correlation length
is set by the nonlocality scale and not by the wavelength.

Thirdly, the correlated variance grows faster than linearly (bottom panel),
with $e$-folding times between 10 and $30\,\ell$. The domain is too small
to decide whether this is a transient, a diffusion or an instability of
the retarded evolution.

With $\tau_c$ of order $\ell_k$, the Kubo number of the frequency noise is
$K\simeq\sigma_\phi$, namely the correlated phase rms over one correlation length.
The noise spectrum is flat up to $f\sim1/\ell_k$, and a detector working at
frequency $f$ sees only a fraction of order $f\ell_k$ of this noise, which is below
$10^{-23}$ in the band of ground-based detectors even for a nonlocality scale
as large as $10^{-18}$\,m. If this two-dimensional test is representative,
causal sets lie in case (ii) of Section~\ref{sec:open}, and the resulting phase
noise is strongly suppressed in GW data, unless its growth over macroscopic
distances compensates for this suppression. Clearly, this test has limitations,
since the field has no polarization, the massless propagator is special,
the domains are small, and only one operator was used. The limitation to a
single operator is addressed in Section~\ref{sec:cst4d}, while tensor propagation
is examined in the subsequent subsection.

\subsection{Higher-dimensional scalar-field tests}
\label{sec:cst4d}

We now extend the analysis to higher spacetime dimensions, examining
the correlation structure of the fluctuations for different causal
set propagation operators.

\emph{Link propagator.} In $3+1$ dimensions the retarded propagator of a massless
field on a causal set is proportional to the link matrix \cite{Johnston:2008za},
namely an element $x$ receives contributions from the source elements $y\prec x$
with no element between them. We sprinkled, at density $\rho=\ell^{-4}$, a compact
source of radius $a=5\,\ell$ oscillating as $e^{i\omega t}$, together with the thin
slab around the null rays connecting it to observers at distance $D$. We varied
$D$ from $30$ to $10^5\,\ell$, with 16 sprinklings per distance and 64 at
$D=10^5\,\ell$. In Fig.~\ref{fig:cst4d} (left panel) the mean number of links
satisfies $\bar n\,D=640\pm40$, in agreement with the analytic value
$\tfrac43\pi a^3\sqrt{24}/4\simeq641$, reproducing the $1/r$ decrease of
the continuum field. Additionally, the fluctuations lose their correlation
after $\tau_c\simeq0.8\,\ell^2/D$ at all distances.

Both results can be derived analytically. The squared proper time grows linearly
with the retarded time of the observer, $\tau^2\simeq2D(u-u_y)-r_\perp^2$, and the
probability of a link is $e^{-\rho\pi\tau^4/24}$. Two observers separated by
$\Delta u$ bound nested intervals ($x_1\prec x_2$), and thus a link to the later
one implies a link to the earlier one. This gives
\begin{equation}
\bar n=\frac{\sqrt{24}}{4}\,\frac{\sqrt\rho\,V_{\rm src}}{D},\qquad
C(\Delta u)\simeq\mathrm{erfc}\!\Big(2D\Delta u\sqrt{\pi\rho/24}\Big),
\label{eq:links}
\end{equation}
where $V_{\rm src}$ is the spatial volume of the source. The correlation falls to
$1/e$ at $\tau_c=0.88\,\ell^2/D$.

We examined the assumption of independent links in Eq.~\eqref{eq:links}
with an exact simulation of the far zone, using the variables $\tilde u=2Du$
and $s=(t+z)/2D$, for which the cost of generating the link count does not
depend on $D$. For $a=5\,\ell$ and $D/a=4$, $8$, $32$, $128$ and $512$,
we find $\bar n D=640\pm2$, while the Fano factor $F=\mathrm{Var}(n)/\bar n$
is $1.93$, $1.47$, $1.12$, $1.02$ and $1.006$, respectively.
Hence, the correlations between links constitute a near-zone effect,
$F-1\simeq4\,a/D$ (and $5\,a/D$ for $a=10\,\ell$).
In the same sequence we obtain $\tau_cD/\ell^2=0.73$, $0.78$, $0.85$, $0.87$
and $0.875$, while the largest deviation from the correlation function
\eqref{eq:links} decreases from $0.09$ to $0.003$.

In the far zone the spectrum of $n$ is flat for frequencies well below
$D/\ell^2$, with the level
$\bar n\int C\,\dd\Delta u=\bar n\sqrt{24}/(\pi\sqrt\rho\,D)$, which the
simulations reproduce within $2\%$ for $D/a\ge128$. Therefore, the relative
variance of the received amplitude, averaged over a time $T_d$, is
\begin{equation}
\frac{\langle\delta n^2\rangle_{T_d}}{\bar n^2}=\frac{4}{\pi}\,\frac{1}{\rho\,V_{\rm
src}\,T_d}\equiv\frac{4}{\pi N_4},
\label{eq:N4}
\end{equation}
where $N_4$ is the number of causal set elements in the four-volume swept by the
source during the time $T_d$. The distance does not appear, since the decrease
of the number of links with $D$ is compensated by the faster loss of their
correlation. This is stationary amplitude noise, analogous to case (ii\,b)
of Section~\ref{sec:open}, arising from the Poisson fluctuations of the number
of elements that take part in the emission. For a source similar to GW170817,
with $V_{\rm src}\sim(100\,\mathrm{km})^3$, $T_d\sim10$\,ms and $\ell=\ell_P$,
we obtain $N_4\sim10^{160}$ and a relative amplitude noise of order $10^{-80}$.

No loss of coherence was found for the same propagator in \cite{Dowker:2010pq}.
Equations~\eqref{eq:links} and \eqref{eq:N4} add the temporal correlation of
the fluctuations and their level in a given band. For GW170817 we have
$D\simeq8\times10^{58}\ell_P$ and $\tau_c\sim10^{-102}$\,s.

\begin{figure}[ht!]
\includegraphics[width=1.0\columnwidth]{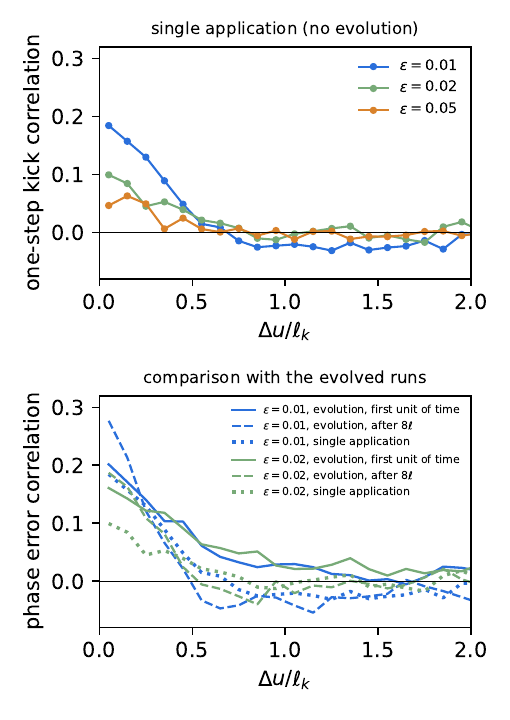}
\caption{{\it{Instability-free test of the $3+1$ dimensional Benincasa-Dowker
operator.
Top: correlation of the one-step kick
$\delta(x)$, obtained by a single application of the operator to the exact wave,
between transversely close elements, as a
function of the wavefront separation in units of $\ell_k$. Bottom: comparison with
the
evolved runs of
Fig.~\ref{fig:cst4d} in their first unit of time (solid) and after $8\,\ell$
(dashed), and with the single application
(dotted).}}}
\label{fig:kick4d}
\end{figure}

\begin{figure*}[ht!]
\includegraphics[width=\textwidth]{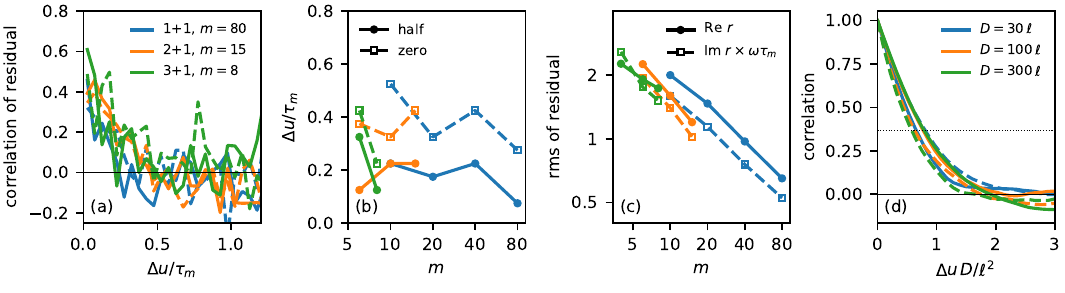}
\caption{{\it{Single-application test of the local operator \eqref{eq:BK} of
\cite{Boguna:2025loc} and of the spin-two link
propagator \eqref{eq:Ktensor}. (a) Correlation of the residual $r=\mathcal
B\phi/(\omega^2\phi)$ between elements on the
same ray ($|\Delta\lambda|<0.05\,\tau_m$, $|\Delta x_\perp|<0.15\,\tau_m$) as a
function of the wavefront separation, for
the largest $m$ in each dimension, for the real part (solid) and the imaginary part
(dashed). (b) Lag at which the shared
part of the real residual falls to half (circles) and to zero (squares), in units of
$\tau_m$. (c) Rms of the real part of
the residual and of the imaginary part multiplied by $\omega\tau_m$, as functions of
$m$. (d) Spin-two link propagator:
correlation across wavefronts of the scalar link count (solid) and of the helicity
phase $\psi$ (dashed) for three
distances.}}}
\label{fig:bk}
\end{figure*}
\emph{Benincasa-Dowker operator.} We also evolved a plane wave with the smeared
retarded operator in $3+1$ dimensions \cite{Benincasa:2010ac},
$\phi(x)=\epsilon\sum_{y\prec x}f_4\big(n(x,y),\epsilon\big)\phi(y)$, with
$f_4=(1-\epsilon)^n[1-9rn+8r^2n(n-1)-\tfrac43r^3n(n-1)(n-2)]$,
$r=\epsilon/(1-\epsilon)$ and $\ell_k=\ell\epsilon^{-1/4}$.
We used a torus of $10\times10\times24\,\ell^3$ evolved for $17\,\ell$,
with exact data for $t<9\,\ell$ ($N\simeq4.1\times10^4$, three sprinklings
for each of $\epsilon=0.01$ and $0.02$). After the first unit of time the mean
error of the constant mode is below $0.11$ and $0.3$ for $\epsilon=0.02$
and $0.01$, respectively. The amplitude of the ensemble-averaged wave decreases
from about $0.95$ to $0.67$ for $\epsilon=0.02$ and varies between $0.3$ and
$0.84$ for $\epsilon=0.01$, while its phase drifts by up to $0.4$ and $0.6$\,rad,
respectively. The phase variance grows during propagation
(see Fig.~\ref{fig:cst4d}, right panel), reaching values between $0.5$ and
$2\,\mathrm{rad}^2$. Nevertheless, between $13\%$ and $28\%$ of the variance
is shared by transversely close elements ($\Delta x_\perp<\ell_k/2$), and
between $2\%$ and $8\%$ by all pairs. The shared part decays over
$\Delta u\simeq0.5\,\ell_k$, and its range does not increase during the
evolution (see middle panel).

Hence, both propagation laws agree with the two-dimensional result.
The growth of the variance and the degradation of the mean wave in the
four-dimensional Benincasa-Dowker evolution agree with the continuum
instability found in \cite{Aslanbeigi:2014zva}, where no stable alternative
within the family of generalized operators in four dimensions was found.

\emph{Separating the correlation structure from the instability.}
In order to isolate the intrinsic noise of the operator, we applied it once
to the exact wave, calculating
$\hat\phi(x)=\epsilon\sum_{y\prec x}f_4\big(n(x,y),\epsilon\big)\phi(y)$ with
$\phi=e^{ik(t-z)}$ exact on all of its past, and extracting the one-step kick
$\delta(x)=\arg[\hat\phi(x)/\phi(x)]$. Since nothing is propagated from earlier
errors, the continuum instability cannot contribute. We used a torus of
$10\times10\times16\,\ell^3$ evolved over $16\,\ell$ ($N\simeq2.6\times10^4$),
with three sprinklings for $\epsilon=0.01$, $0.02$ and $0.05$.
We obtain $|\langle\hat\phi/\phi\rangle|$ between $0.91$ and $1.00$, a mean
phase of at most $0.12$\,rad, and kick variances of $0.35$, $0.97$ and
$1.9\,\mathrm{rad}^2$, respectively.

As we observe in Fig.~\ref{fig:kick4d}, the fraction shared by transversely
close elements is $18\%$, $10\%$ and $5\%$ at the smallest separation and
falls to zero by $\Delta u\simeq0.5\,\ell_k$, while for all pairs it is
below $4\%$. The evolved runs show the same decay length before any growth
and after $8\,\ell$ of evolution. Hence, the correlation length is a property
of the operator itself and not of the instability, and the fraction of noise
within a GW band remains suppressed by $f\tau_c\lesssim f\ell_k$.

\emph{A local operator of a different type.} Bogu\~n\'a and Krioukov recently
constructed a local d'Alembertian from intrinsic estimates of timelike and
spacelike distances \cite{Boguna:2025loc}. At an element $a_0$ it reads
\begin{equation}
\begin{split}
\tau_m^2\,\mathcal B\phi(a_0)=&-(C+d+1)\big[\phi(a_m)+\phi(a_{-m})-2\phi(a_0)\big]\\
&+C\big[\bar\phi^++\bar\phi^--2\phi(a_0)\big],
\end{split}
\label{eq:BK}
\end{equation}
where $d$ is the number of spatial dimensions, $a_{\pm m}$ are elements $m$
links to the future and to the past of $a_0$ on a longest chain through it,
$\tau_m=\alpha_d m\,\rho^{-1/(d+1)}$ is the estimated proper time, and
$\bar\phi^\pm$ are the averages of $\phi$ over the elements $m$ links from
$a_0$ that lie within a proper distance $l_c=2\tau_m/3$ of $a_{\pm m}$.
The constant $C$ is fixed by the second moments of these two sets, for
instance $C=243/29$ in $2+1$ dimensions. Since the operator is symmetric
in time, we used the single-application test.

Following \cite{Boguna:2025loc}, we took the spatial distances from
the embedding, to which the causal overlap estimator of
\cite{Boguna:2024ovl} converges. Calibrating $\tau_m$ using the mean
proper time of $a_{\pm m}$ gives $\alpha_d$ between $0.77$ and $0.95$.
We considered $m=10$, $20$, $40$ and $80$ in $1+1$ dimensions, $m=6$, $10$
and $15$ in $2+1$, and $m=4$, $6$ and $8$ in $3+1$, with one to six
sprinklings each. We applied $\mathcal B$ to $t^2$ and $z^2$ to check
the normalization, and to the exact null wave $e^{i\omega(t-z)}$ with
$\omega\tau_m$ between $0.05$ and $0.5$, recording the residual
$r=\mathcal B\phi/(\omega^2\phi)$, which vanishes in the continuum.

In $1+1$ and $2+1$ dimensions the mean of $\mathcal B$ on the quadratic
fields is within $16\%$ of the continuum value at the smallest $m$ and
within $10\%$ at the largest ($3\%$ for $m=80$ in $1+1$). In $3+1$ dimensions
the mean on $t^2$ is $2.6$ and $1.5$ times the continuum value for $m=4$
and $6$, and within $14\%$ of it for $m=8$. Moreover, the $m=4$ run has
too few targets for the correlation analysis, illustrating the limitations
discussed in \cite{Boguna:2025loc}.

The real part of the residual is a phase noise with rms between $0.65$
and $2.3$, independent of $\omega$. The imaginary part has rms between
$0.5$ and $2.6$ in units of $(\omega\tau_m)^{-1}$ and arises from the
asymmetry of the neighborhood, acting on the amplitude and growing at low
frequencies. Both parts decrease with $m$, roughly as $m^{-1/2}$ in $1+1$
and as $m^{-0.7}$ in $2+1$ dimensions, in agreement with the self-averaging
found in \cite{Boguna:2025loc}. As we observe in Fig.~\ref{fig:bk}, between
$15\%$ and $70\%$ of the residual is shared by neighboring elements on the
same ray. The shared part falls to half within $\Delta u\simeq(0.1$ to
$0.3)\,\tau_m$ and vanishes by $\Delta u\simeq(0.2$ to $0.7)\,\tau_m$, in all
three dimensions and for all analyzed $m$. Along the ray the correlation
length is of order $0.1\,\tau_m$. Hence, for this operator too we have
$f\tau_c<f\tau_m\ll1$ in any GW band, and the noise is motionally narrowed.

\subsection{Polarization and tensor propagation}

All the simulations above use scalar fields, while GWs have helicity $\pm2$.
The argument of Section~\ref{sec:field} extends to the polarization.
A rotation of the polarization basis about the ray that is compatible with
the eikonal form must be constant on wavefronts, $\psi=\psi(S)$, and acts on
the two helicity components through the phases $e^{\pm2i\psi}$. A constant
$\psi$ is degenerate with the polarization angle of the source, and thus
only its variation across wavefronts can be observed. The Kubo argument
applies to polarization noise with $\Delta\to2\Delta_\psi$. A factor of
order unity in $\Delta$ cannot change the suppression due to microscopic
correlation times. Hence, polarization would be important if the tensor
structure produced correlations over macroscopic times.

\emph{A tensor propagator.} We examined this with a spin-two version of the
link propagator. In flat spacetime the radiative part of the retarded Green
function of a transverse-traceless field is the scalar one multiplied by
the projector $\Lambda_{ij,kl}(\hat n)$ onto the plane orthogonal to the line
of sight. On a causal set the natural counterpart is
\begin{equation}
K_{ij,kl}(x,y)=\frac{\sqrt\rho}{2\sqrt6\,\pi}\,L(x,y)\,\Lambda_{ij,kl}(\hat n_{xy}),
\label{eq:Ktensor}
\end{equation}
in which every link carries the projector onto its own spatial direction
$\hat n_{xy}$. For a link at an angle $\theta$ to the line of sight, a helicity
$+2$ wave keeps its helicity with amplitude $\cos^8(\theta/2)+\sin^8(\theta/2)$,
and it is converted to helicity $-2$ with amplitude $\tfrac18\sin^4\theta$.
Since the first factor is real, no single link produces a helicity-dependent
phase.

We repeated the long-distance runs of Fig.~\ref{fig:cst4d} for $D$ between
$30$ and $3000\,\ell$, with sixteen sprinklings each and a source of radius
$5\,\ell$ with polarization $e_{+2}$. The mean amplitude of the $+2$ component
agrees with the above prediction to better than $10^{-4}$. The helicity
phase $\psi=-\tfrac12\arg(A_{+2}/A_0)$, measured relative to the scalar field
$A_0$ on the same links, has rms $(0.03$ to $0.06)\,\theta_{\rm rms}^2$,
where $\theta_{\rm rms}\simeq a/D$ is the spread of the link directions.
This is $4\times10^{-7}$\,rad at $D=10^3\,\ell$, and it falls as $D^{-2}$,
while the conversion to helicity $-2$ is of order $\theta_{\rm rms}^4$.
The fluctuations of $\psi$ lose their correlation across wavefronts at
the same lag as those of the scalar field, $(0.5$ to $0.9)\,\ell^2/D$,
within the lag resolution, as can be seen in Fig.~\ref{fig:bk}(d).
Therefore, the tensor structure produces very small polarization noise
and leaves $\tau_c$ unchanged.

For the evolution operators considered above, a linear scalar operator
applied to the Cartesian components of $h_{ij}$ multiplies every component
by the same factor, and thus the polarization tensor is preserved exactly.
A further source of polarization noise could arise from local frames
reconstructed from the order itself, which we have not modeled.
This is the field-level counterpart of the photon polarization diffusion
of \cite{Contaldi:2010fv}, which was derived from the kinetic law.

%=====================================================================
\section{Conclusions}
\label{sec:outlook}

Causal set theory makes spacetime discrete without violating Lorentz invariance,
and thus the usual Lorentz-violating signatures of quantum gravity phenomenology
need not appear. In this work we investigated whether gravitational waves can
detect swerves, namely the stochastic diffusion and drift of the energy of
massless quanta. For the causal set propagation prescriptions examined here,
the answer is negative, and the limitation is not observational but dynamical.

In particular, we solved the massless swerve equation exactly in an expanding
Universe, showing that the cosmology enters only through a single distance
integral. Furthermore, we found that a swerve reparametrizes the phase on each
wavefront, and that under quasi-free dynamics the spectrum inherits the kinetic
law without suppression by the occupation number. For the noise model considered
here the kinetic line shape is recovered for Kubo number $K\gtrsim3$.
In this regime, the waveform acquires two ppE phase terms, with exponents
$b=-8$ and $b=-13/2$. For static noise, resolved GWs reach sensitivities of
$\kone\sim10^{-53}\,\mathrm{J\,s^{-1}}$ with existing data and $10^{-59}$ to
$10^{-61}\,\mathrm{J\,s^{-1}}$ with ET and LISA. Within the kinetic regime,
the sensitivity improves by one to three orders of magnitude if the noise
varies during the signal.

However, on causal sets the kicks lose their correlation within microscopic
intervals. We found this behavior for the smeared retarded d'Alembertian in
$1+1$ and $3+1$ dimensions, the link propagator, the local operator of
Bogu\~n\'a and Krioukov in $1+1$, $2+1$ and $3+1$ dimensions, and a spin-two
link propagator. Additionally, in the far zone of the link propagator we
obtain $\tau_c=0.88\,\ell^2/D$, and a relative amplitude noise of order
$10^{-80}$ for a binary neutron star, arising from the Poisson fluctuations
of the number of causal set elements in the four-volume of the source,
Eq.~\eqref{eq:N4}. Hence, motional narrowing strongly suppresses the effect
within gravitational-wave bands. This is the main result of the present work.

The above results have three consequences. Firstly, the forecasts of
Table~\ref{tab:bounds} remain relevant for Lorentz-invariant swerve
phenomenology \cite{Albertini:2024sdm,Mentasti:2025cov}, but do not constrain
the causal set propagation models investigated here. Secondly, our analysis
reconciles the swerve picture with the coherent propagation found in
\cite{Dowker:2010pq}, and suggests that the CMB bounds of
\cite{Philpott:2008vd} should be reconsidered at the level of fields.
Thirdly, while microscopic correlations suppress swerve signatures in
coherent signals, cosmological imprints of discreteness, such as the
everpresent cosmological constant \cite{Ahmed:2002mj} or dark energy of
topological origin
\cite{Tsilioukas:2023tdw,Anagnostopoulos:2025tax,Tsilioukas:2024seh,
Petronikolou:2025mlm,Tsilioukas:2026gvy,Tsilioukas:2026xvc},
arise from global properties of spacetime and are not affected by this argument.

It would be interesting to perform a hierarchical ppE reanalysis of GW170817
and the GWTC-4 catalogue using full inspiral, merger and ringdown waveforms
with spins, in order to transform the forecasts into bounds. Additionally,
the lensed-pair test \eqref{eq:lens} could be applied to current lensing
candidates. Furthermore, larger four-dimensional simulations, particularly
with the local operator of \cite{Boguna:2025loc} at converged values of $m$,
as well as tensor propagation with local frames reconstructed from the causal
order, would allow us to further investigate the phenomenology of causal
set discreteness. These investigations are left for future projects.

\section*{Data availability}
The code and the data that support the findings of this article are openly available
\cite{Tsilioukas:2026code}.

\begin{acknowledgments}
The authors would like to acknowledge the contribution of the LISA CosWG, and of COST
Actions CA21136 ``Addressing
observational tensions in cosmology with systematics and fundamental physics
(CosmoVerse)'', CA21106 ``COSMIC WISPers in
the Dark Universe: Theory, astrophysics and experiments (CosmicWISPers)'', and
CA23130 ``Bridging high and low energies in
search of quantum gravity (BridgeQG)''. AP was partially supported by
Proyecto Fondecyt Regular Folio 1240514
\end{acknowledgments}

\appendix
\section{Numerical methods and conventions}
\label{app:numerics}

We consider a flat Friedmann-Robertson-Walker geometry and the
 $\Lambda$CDM scenario with $H_0=67.7\,\mathrm{km\,s^{-1}Mpc^{-1}}$ and
$\Omega_m=0.31$. The Monte Carlo verification of the analytical distribution
\eqref{eq:exact} uses $2\times10^5$ trajectories and 4000 cosmic time steps of a
full-truncation Euler-Maruyama scheme.

The Fisher integrals use $4\times10^4$ logarithmically spaced frequencies between
$f_{\rm low}$ and $f_{\rm ISCO}=4400\,(M_\odot/M)$\,Hz, where for LISA
$f_{\rm low}$ is the frequency four years before coalescence. The derivatives
of the TaylorF2 phase are analytic, and the marginalized errors are obtained
from a QR factorization of the weighted design matrix.

The covariance \eqref{eq:Ctauc} is evaluated on $3000$ logarithmic frequency cells,
with
$\sigma_f$ constant in each cell and the Ornstein-Uhlenbeck kernel integrated exactly
over every pair of cells, so that
the white and the static limits are both exact, and the GR directions are removed
with an orthonormal basis in the
weighted inner product.

In the far-zone simulation of the link propagator, a source element $y$ is linked to
the observer
for $\tilde u_y+r_y^2\le\tilde u<\min_p[\tilde u_p+r_p^2/(1-s_p)]$, where the minimum
is over the sprinkled elements $p$
with $(\tilde u_p-\tilde u_y)s_p\ge|\bm r_p-\bm r_y|^2$, the sprinkling has density
$\rho/2$ in
$\dd\tilde u\,\dd s\,\dd^2r$, and the source elements have density
$\rho\sqrt{a^2-r^2}/D$ in $\dd\tilde u\,\dd^2r$. All
scripts, together with the summary data of every causal set run, are available at
\cite{Tsilioukas:2026code}.

\section{Validity of the static template and numerical checks}
\label{app:static}

The $L^1$ distance of the line shapes of Fig.~\ref{fig:kubo} from the
kinetic Gaussian is $1.16$, $0.25$, $0.08$ and $0.03$ for $K=0.1$,
$1$, $3$ and $10$, respectively. At the static sensitivities of
Table~\ref{tab:bounds} we have
$2\pi\sigma_f(f_{\rm low})T\simeq20$ to $150$, and hence Proposition 2
requires only $\tau_c\gtrsim(0.02$ to $0.15)\,T$, depending on the source.
Therefore, the diffusion sector of a field-level swerve has two
parameters, $\kone$ and $\tau_c$, subject to $K\gtrsim3$.
Note that a white phase diffusion model whose Lorentzian width is set equal
to $\sigma_f$ violates Proposition 2, and thus it is not a consistent
realization of the kinetic law.

We examined how well the one-parameter template \eqref{eq:map} describes
noise with a finite $\tau_c$. For a chirp similar to GW170817, between
30 and 400\,Hz ($T=55$\,s), we generated Ornstein-Uhlenbeck frequency noise
with $\sigma_f\propto f^{1/2}$. The resulting phase was weighted by the
signal-to-noise ratio and projected onto the directions that are degenerate
with the GR parameters ($\phi_c$, $t_c$, $\mathcal{M}$), and we calculated
the fraction of the remaining variance that is captured by the static
template.

\begin{figure}[t]
\includegraphics[width=0.47\textwidth]{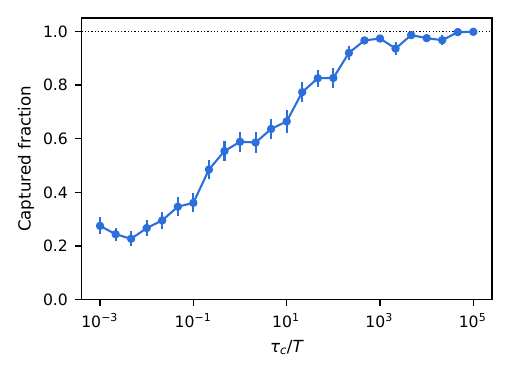}
\caption{{\it{Fraction of the non-GR phase variance of a chirp similar to
GW170817 that is captured by the static swerve template, as a function
of the noise correlation time $\tau_c$ in units of the in-band duration
$T$. Each point is an average over 60 realizations.}}}
\label{fig:completeness}
\end{figure}

As we observe in Fig.~\ref{fig:completeness}, this fraction is $0.59$
for $\tau_c=T$, $0.66$ for $10\,T$, $0.97$ for $10^3\,T$ and $0.998$
for $10^5\,T$. The part that is not captured is itself non-GR phase noise.
Its contribution to the detection power is quantified in
Section~\ref{sec:tauc}.

In the case of stationary Gaussian phase noise, a fraction
$1-e^{-\sigma_\phi^2}$ of the power is transferred to a pedestal of
width $\tau_c^{-1}$. We verified the amplitude reduction
\eqref{eq:DW} and the residual phase variance with a direct simulation.
For $\sigma_\phi^2$ between $0.1$ and $2$ the amplitude agrees with
Eq.~\eqref{eq:DW} to better than $10^{-3}$. Note that inserting
$\Delta\sim\sigma_\phi/\tau_c$ in $D_\phi=2\Delta^2\tau_c$ would
overestimate the effect by many orders of magnitude, since that
expression holds for the Ornstein-Uhlenbeck frequency noise of
case (ii\,a), and not for case (ii\,b).

Finally, for GW170817, where $d_L^{\rm GW}=40^{+8}_{-14}$\,Mpc
\cite{LIGOScientific:2017vwq} and the host galaxy lies at
$40.7\pm2.4$\,Mpc \cite{Cantiello:2018ffy}, the amplitude reduction
\eqref{eq:DW} implies $\sigma_\phi^2\lesssim0.3$ at the $1\sigma$
level for fast multiplicative phase noise accumulated over $40$\,Mpc.

\bibliography{main}

\begin{thebibliography}{72}%
\makeatletter
\providecommand \@ifxundefined [1]{%
 \@ifx{#1\undefined}
}%
\providecommand \@ifnum [1]{%
 \ifnum #1\expandafter \@firstoftwo
 \else \expandafter \@secondoftwo
 \fi
}%
\providecommand \@ifx [1]{%
 \ifx #1\expandafter \@firstoftwo
 \else \expandafter \@secondoftwo
 \fi
}%
\providecommand \natexlab [1]{#1}%
\providecommand \enquote  [1]{``#1''}%
\providecommand \bibnamefont  [1]{#1}%
\providecommand \bibfnamefont [1]{#1}%
\providecommand \citenamefont [1]{#1}%
\providecommand \href@noop [0]{\@secondoftwo}%
\providecommand \href [0]{\begingroup \@sanitize@url \@href}%
\providecommand \@href[1]{\@@startlink{#1}\@@href}%
\providecommand \@@href[1]{\endgroup#1\@@endlink}%
\providecommand \@sanitize@url [0]{\catcode `\\12\catcode `\$12\catcode
  `\&12\catcode `\#12\catcode `\^12\catcode `\_12\catcode `\%12\relax}%
\providecommand \@@startlink[1]{}%
\providecommand \@@endlink[0]{}%
\providecommand \url  [0]{\begingroup\@sanitize@url \@url }%
\providecommand \@url [1]{\endgroup\@href {#1}{\urlprefix }}%
\providecommand \urlprefix  [0]{URL }%
\providecommand \Eprint [0]{\href }%
\providecommand \doibase [0]{https://doi.org/}%
\providecommand \selectlanguage [0]{\@gobble}%
\providecommand \bibinfo  [0]{\@secondoftwo}%
\providecommand \bibfield  [0]{\@secondoftwo}%
\providecommand \translation [1]{[#1]}%
\providecommand \BibitemOpen [0]{}%
\providecommand \bibitemStop [0]{}%
\providecommand \bibitemNoStop [0]{.\EOS\space}%
\providecommand \EOS [0]{\spacefactor3000\relax}%
\providecommand \BibitemShut  [1]{\csname bibitem#1\endcsname}%
\let\auto@bib@innerbib\@empty
%</preamble>
\bibitem [{\citenamefont {Abbott}\ \emph {et~al.}(2016)\citenamefont {Abbott}
  \emph {et~al.}}]{LIGOScientific:2016aoc}%
  \BibitemOpen
  \bibfield  {author} {\bibinfo {author} {\bibfnamefont {B.~P.}\ \bibnamefont
  {Abbott}} \emph {et~al.} (\bibinfo {collaboration} {LIGO Scientific,
  Virgo}),\ }\bibfield  {title} {\bibinfo {title} {{Observation of
  Gravitational Waves from a Binary Black Hole Merger}},\ }\href
  {https://doi.org/10.1103/PhysRevLett.116.061102} {\bibfield  {journal}
  {\bibinfo  {journal} {Phys. Rev. Lett.}\ }\textbf {\bibinfo {volume} {116}},\
  \bibinfo {pages} {061102} (\bibinfo {year} {2016})},\ \Eprint
  {https://arxiv.org/abs/1602.03837} {arXiv:1602.03837 [gr-qc]} \BibitemShut
  {NoStop}%
\bibitem [{\citenamefont {Mattingly}(2005)}]{Mattingly:2005re}%
  \BibitemOpen
  \bibfield  {author} {\bibinfo {author} {\bibfnamefont {D.}~\bibnamefont
  {Mattingly}},\ }\bibfield  {title} {\bibinfo {title} {{Modern tests of
  Lorentz invariance}},\ }\href {https://doi.org/10.12942/lrr-2005-5}
  {\bibfield  {journal} {\bibinfo  {journal} {Living Rev. Rel.}\ }\textbf
  {\bibinfo {volume} {8}},\ \bibinfo {pages} {5} (\bibinfo {year} {2005})},\
  \Eprint {https://arxiv.org/abs/gr-qc/0502097} {arXiv:gr-qc/0502097}
  \BibitemShut {NoStop}%
\bibitem [{\citenamefont {Addazi}\ \emph {et~al.}(2022)\citenamefont {Addazi}
  \emph {et~al.}}]{Addazi:2021xuf}%
  \BibitemOpen
  \bibfield  {author} {\bibinfo {author} {\bibfnamefont {A.}~\bibnamefont
  {Addazi}} \emph {et~al.},\ }\bibfield  {title} {\bibinfo {title} {{Quantum
  gravity phenomenology at the dawn of the multi-messenger era{\textemdash}A
  review}},\ }\href {https://doi.org/10.1016/j.ppnp.2022.103948} {\bibfield
  {journal} {\bibinfo  {journal} {Prog. Part. Nucl. Phys.}\ }\textbf {\bibinfo
  {volume} {125}},\ \bibinfo {pages} {103948} (\bibinfo {year} {2022})},\
  \Eprint {https://arxiv.org/abs/2111.05659} {arXiv:2111.05659 [hep-ph]}
  \BibitemShut {NoStop}%
\bibitem [{\citenamefont {Alves~Batista}\ \emph {et~al.}(2025)\citenamefont
  {Alves~Batista} \emph {et~al.}}]{AlvesBatista:2023wqm}%
  \BibitemOpen
  \bibfield  {author} {\bibinfo {author} {\bibfnamefont {R.}~\bibnamefont
  {Alves~Batista}} \emph {et~al.},\ }\bibfield  {title} {\bibinfo {title}
  {{White paper and roadmap for quantum gravity phenomenology in the
  multi-messenger era}},\ }\href {https://doi.org/10.1088/1361-6382/ad605a}
  {\bibfield  {journal} {\bibinfo  {journal} {Class. Quant. Grav.}\ }\textbf
  {\bibinfo {volume} {42}},\ \bibinfo {pages} {032001} (\bibinfo {year}
  {2025})},\ \Eprint {https://arxiv.org/abs/2312.00409} {arXiv:2312.00409
  [gr-qc]} \BibitemShut {NoStop}%
\bibitem [{\citenamefont {Riess}\ \emph {et~al.}(1998)\citenamefont {Riess}
  \emph {et~al.}}]{SupernovaSearchTeam:1998fmf}%
  \BibitemOpen
  \bibfield  {author} {\bibinfo {author} {\bibfnamefont {A.~G.}\ \bibnamefont
  {Riess}} \emph {et~al.} (\bibinfo {collaboration} {Supernova Search Team}),\
  }\bibfield  {title} {\bibinfo {title} {{Observational evidence from
  supernovae for an accelerating universe and a cosmological constant}},\
  }\href {https://doi.org/10.1086/300499} {\bibfield  {journal} {\bibinfo
  {journal} {Astron. J.}\ }\textbf {\bibinfo {volume} {116}},\ \bibinfo {pages}
  {1009} (\bibinfo {year} {1998})},\ \Eprint
  {https://arxiv.org/abs/astro-ph/9805201} {arXiv:astro-ph/9805201}
  \BibitemShut {NoStop}%
\bibitem [{\citenamefont {Perlmutter}\ \emph {et~al.}(1999)\citenamefont
  {Perlmutter} \emph {et~al.}}]{SupernovaCosmologyProject:1998vns}%
  \BibitemOpen
  \bibfield  {author} {\bibinfo {author} {\bibfnamefont {S.}~\bibnamefont
  {Perlmutter}} \emph {et~al.} (\bibinfo {collaboration} {Supernova Cosmology
  Project}),\ }\bibfield  {title} {\bibinfo {title} {{Measurements of $\Omega$
  and $\Lambda$ from 42 high redshift supernovae}},\ }\href
  {https://doi.org/10.1086/307221} {\bibfield  {journal} {\bibinfo  {journal}
  {Astrophys. J.}\ }\textbf {\bibinfo {volume} {517}},\ \bibinfo {pages} {565}
  (\bibinfo {year} {1999})},\ \Eprint {https://arxiv.org/abs/astro-ph/9812133}
  {arXiv:astro-ph/9812133} \BibitemShut {NoStop}%
\bibitem [{\citenamefont {Weinberg}(1989)}]{Weinberg:1988cp}%
  \BibitemOpen
  \bibfield  {author} {\bibinfo {author} {\bibfnamefont {S.}~\bibnamefont
  {Weinberg}},\ }\bibfield  {title} {\bibinfo {title} {{The Cosmological
  Constant Problem}},\ }\href {https://doi.org/10.1103/RevModPhys.61.1}
  {\bibfield  {journal} {\bibinfo  {journal} {Rev. Mod. Phys.}\ }\textbf
  {\bibinfo {volume} {61}},\ \bibinfo {pages} {1} (\bibinfo {year}
  {1989})}\BibitemShut {NoStop}%
\bibitem [{\citenamefont {Abdalla}\ \emph {et~al.}(2022)\citenamefont {Abdalla}
  \emph {et~al.}}]{Abdalla:2022yfr}%
  \BibitemOpen
  \bibfield  {author} {\bibinfo {author} {\bibfnamefont {E.}~\bibnamefont
  {Abdalla}} \emph {et~al.},\ }\bibfield  {title} {\bibinfo {title} {{Cosmology
  intertwined: A review of the particle physics, astrophysics, and cosmology
  associated with the cosmological tensions and anomalies}},\ }\href
  {https://doi.org/10.1016/j.jheap.2022.04.002} {\bibfield  {journal} {\bibinfo
   {journal} {JHEAp}\ }\textbf {\bibinfo {volume} {34}},\ \bibinfo {pages} {49}
  (\bibinfo {year} {2022})},\ \Eprint {https://arxiv.org/abs/2203.06142}
  {arXiv:2203.06142 [astro-ph.CO]} \BibitemShut {NoStop}%
\bibitem [{\citenamefont {Di~Valentino}\ \emph {et~al.}(2025)\citenamefont
  {Di~Valentino} \emph {et~al.}}]{CosmoVerseNetwork:2025alb}%
  \BibitemOpen
  \bibfield  {author} {\bibinfo {author} {\bibfnamefont {E.}~\bibnamefont
  {Di~Valentino}} \emph {et~al.} (\bibinfo {collaboration} {CosmoVerse
  Network}),\ }\bibfield  {title} {\bibinfo {title} {{The CosmoVerse White
  Paper: Addressing observational tensions in cosmology with systematics and
  fundamental physics}},\ }\href {https://doi.org/10.1016/j.dark.2025.101965}
  {\bibfield  {journal} {\bibinfo  {journal} {Phys. Dark Univ.}\ }\textbf
  {\bibinfo {volume} {49}},\ \bibinfo {pages} {101965} (\bibinfo {year}
  {2025})},\ \Eprint {https://arxiv.org/abs/2504.01669} {arXiv:2504.01669
  [astro-ph.CO]} \BibitemShut {NoStop}%
\bibitem [{\citenamefont {Saridakis}\ \emph {et~al.}(2021)\citenamefont
  {Saridakis} \emph {et~al.}}]{CANTATA:2021asi}%
  \BibitemOpen
  \bibfield  {author} {\bibinfo {author} {\bibfnamefont {E.~N.}\ \bibnamefont
  {Saridakis}} \emph {et~al.} (\bibinfo {collaboration} {CANTATA}),\ }\href
  {https://doi.org/10.1007/978-3-030-83715-0} {\emph {\bibinfo {title}
  {{Modified Gravity and Cosmology: An Update by the CANTATA Network}}}}\
  (\bibinfo  {publisher} {Springer},\ \bibinfo {year} {2021})\ \Eprint
  {https://arxiv.org/abs/2105.12582} {arXiv:2105.12582 [gr-qc]} \BibitemShut
  {NoStop}%
\bibitem [{\citenamefont {Nojiri}\ and\ \citenamefont
  {Odintsov}(2003)}]{Nojiri:2003ft}%
  \BibitemOpen
  \bibfield  {author} {\bibinfo {author} {\bibfnamefont {S.}~\bibnamefont
  {Nojiri}}\ and\ \bibinfo {author} {\bibfnamefont {S.~D.}\ \bibnamefont
  {Odintsov}},\ }\bibfield  {title} {\bibinfo {title} {{Modified gravity with
  negative and positive powers of the curvature: Unification of the inflation
  and of the cosmic acceleration}},\ }\href
  {https://doi.org/10.1103/PhysRevD.68.123512} {\bibfield  {journal} {\bibinfo
  {journal} {Phys. Rev. D}\ }\textbf {\bibinfo {volume} {68}},\ \bibinfo
  {pages} {123512} (\bibinfo {year} {2003})},\ \Eprint
  {https://arxiv.org/abs/hep-th/0307288} {arXiv:hep-th/0307288} \BibitemShut
  {NoStop}%
\bibitem [{\citenamefont {Capozziello}\ and\ \citenamefont
  {De~Laurentis}(2011)}]{Capozziello:2011et}%
  \BibitemOpen
  \bibfield  {author} {\bibinfo {author} {\bibfnamefont {S.}~\bibnamefont
  {Capozziello}}\ and\ \bibinfo {author} {\bibfnamefont {M.}~\bibnamefont
  {De~Laurentis}},\ }\bibfield  {title} {\bibinfo {title} {{Extended Theories
  of Gravity}},\ }\href {https://doi.org/10.1016/j.physrep.2011.09.003}
  {\bibfield  {journal} {\bibinfo  {journal} {Phys. Rept.}\ }\textbf {\bibinfo
  {volume} {509}},\ \bibinfo {pages} {167} (\bibinfo {year} {2011})},\ \Eprint
  {https://arxiv.org/abs/1108.6266} {arXiv:1108.6266 [gr-qc]} \BibitemShut
  {NoStop}%
\bibitem [{\citenamefont {Clifton}\ \emph {et~al.}(2012)\citenamefont
  {Clifton}, \citenamefont {Ferreira}, \citenamefont {Padilla},\ and\
  \citenamefont {Skordis}}]{Clifton:2011jh}%
  \BibitemOpen
  \bibfield  {author} {\bibinfo {author} {\bibfnamefont {T.}~\bibnamefont
  {Clifton}}, \bibinfo {author} {\bibfnamefont {P.~G.}\ \bibnamefont
  {Ferreira}}, \bibinfo {author} {\bibfnamefont {A.}~\bibnamefont {Padilla}},\
  and\ \bibinfo {author} {\bibfnamefont {C.}~\bibnamefont {Skordis}},\
  }\bibfield  {title} {\bibinfo {title} {{Modified Gravity and Cosmology}},\
  }\href {https://doi.org/10.1016/j.physrep.2012.01.001} {\bibfield  {journal}
  {\bibinfo  {journal} {Phys. Rept.}\ }\textbf {\bibinfo {volume} {513}},\
  \bibinfo {pages} {1} (\bibinfo {year} {2012})},\ \Eprint
  {https://arxiv.org/abs/1106.2476} {arXiv:1106.2476 [astro-ph.CO]}
  \BibitemShut {NoStop}%
\bibitem [{\citenamefont {Cai}\ \emph {et~al.}(2016)\citenamefont {Cai},
  \citenamefont {Capozziello}, \citenamefont {De~Laurentis},\ and\
  \citenamefont {Saridakis}}]{Cai:2015emx}%
  \BibitemOpen
  \bibfield  {author} {\bibinfo {author} {\bibfnamefont {Y.-F.}\ \bibnamefont
  {Cai}}, \bibinfo {author} {\bibfnamefont {S.}~\bibnamefont {Capozziello}},
  \bibinfo {author} {\bibfnamefont {M.}~\bibnamefont {De~Laurentis}},\ and\
  \bibinfo {author} {\bibfnamefont {E.~N.}\ \bibnamefont {Saridakis}},\
  }\bibfield  {title} {\bibinfo {title} {{f(T) teleparallel gravity and
  cosmology}},\ }\href {https://doi.org/10.1088/0034-4885/79/10/106901}
  {\bibfield  {journal} {\bibinfo  {journal} {Rept. Prog. Phys.}\ }\textbf
  {\bibinfo {volume} {79}},\ \bibinfo {pages} {106901} (\bibinfo {year}
  {2016})},\ \Eprint {https://arxiv.org/abs/1511.07586} {arXiv:1511.07586
  [gr-qc]} \BibitemShut {NoStop}%
\bibitem [{\citenamefont {Nojiri}\ \emph {et~al.}(2017)\citenamefont {Nojiri},
  \citenamefont {Odintsov},\ and\ \citenamefont {Oikonomou}}]{Nojiri:2017ncd}%
  \BibitemOpen
  \bibfield  {author} {\bibinfo {author} {\bibfnamefont {S.}~\bibnamefont
  {Nojiri}}, \bibinfo {author} {\bibfnamefont {S.~D.}\ \bibnamefont
  {Odintsov}},\ and\ \bibinfo {author} {\bibfnamefont {V.~K.}\ \bibnamefont
  {Oikonomou}},\ }\bibfield  {title} {\bibinfo {title} {{Modified Gravity
  Theories on a Nutshell: Inflation, Bounce and Late-time Evolution}},\ }\href
  {https://doi.org/10.1016/j.physrep.2017.06.001} {\bibfield  {journal}
  {\bibinfo  {journal} {Phys. Rept.}\ }\textbf {\bibinfo {volume} {692}},\
  \bibinfo {pages} {1} (\bibinfo {year} {2017})},\ \Eprint
  {https://arxiv.org/abs/1705.11098} {arXiv:1705.11098 [gr-qc]} \BibitemShut
  {NoStop}%
\bibitem [{\citenamefont {Lovelock}(1971)}]{Lovelock:1971yv}%
  \BibitemOpen
  \bibfield  {author} {\bibinfo {author} {\bibfnamefont {D.}~\bibnamefont
  {Lovelock}},\ }\bibfield  {title} {\bibinfo {title} {{The Einstein tensor and
  its generalizations}},\ }\href {https://doi.org/10.1063/1.1665613} {\bibfield
   {journal} {\bibinfo  {journal} {J. Math. Phys.}\ }\textbf {\bibinfo {volume}
  {12}},\ \bibinfo {pages} {498} (\bibinfo {year} {1971})}\BibitemShut
  {NoStop}%
\bibitem [{\citenamefont {Zwiebach}(1985)}]{Zwiebach:1985uq}%
  \BibitemOpen
  \bibfield  {author} {\bibinfo {author} {\bibfnamefont {B.}~\bibnamefont
  {Zwiebach}},\ }\bibfield  {title} {\bibinfo {title} {{Curvature Squared Terms
  and String Theories}},\ }\href {https://doi.org/10.1016/0370-2693(85)91616-8}
  {\bibfield  {journal} {\bibinfo  {journal} {Phys. Lett. B}\ }\textbf
  {\bibinfo {volume} {156}},\ \bibinfo {pages} {315} (\bibinfo {year}
  {1985})}\BibitemShut {NoStop}%
\bibitem [{\citenamefont {Hawking}(1978)}]{Hawking:1978pog}%
  \BibitemOpen
  \bibfield  {author} {\bibinfo {author} {\bibfnamefont {S.~W.}\ \bibnamefont
  {Hawking}},\ }\bibfield  {title} {\bibinfo {title} {{Space-Time Foam}},\
  }\href {https://doi.org/10.1016/0550-3213(78)90375-9} {\bibfield  {journal}
  {\bibinfo  {journal} {Nucl. Phys. B}\ }\textbf {\bibinfo {volume} {144}},\
  \bibinfo {pages} {349} (\bibinfo {year} {1978})}\BibitemShut {NoStop}%
\bibitem [{\citenamefont {Tsilioukas}\ \emph {et~al.}(2024)\citenamefont
  {Tsilioukas}, \citenamefont {Saridakis},\ and\ \citenamefont
  {Tzerefos}}]{Tsilioukas:2023tdw}%
  \BibitemOpen
  \bibfield  {author} {\bibinfo {author} {\bibfnamefont {S.~A.}\ \bibnamefont
  {Tsilioukas}}, \bibinfo {author} {\bibfnamefont {E.~N.}\ \bibnamefont
  {Saridakis}},\ and\ \bibinfo {author} {\bibfnamefont {C.}~\bibnamefont
  {Tzerefos}},\ }\bibfield  {title} {\bibinfo {title} {{Dark energy from
  topology change induced by microscopic Gauss-Bonnet wormholes}},\ }\href
  {https://doi.org/10.1103/PhysRevD.109.084010} {\bibfield  {journal} {\bibinfo
   {journal} {Phys. Rev. D}\ }\textbf {\bibinfo {volume} {109}},\ \bibinfo
  {pages} {084010} (\bibinfo {year} {2024})},\ \Eprint
  {https://arxiv.org/abs/2312.07486} {arXiv:2312.07486 [gr-qc]} \BibitemShut
  {NoStop}%
\bibitem [{\citenamefont {Tsilioukas}\ and\ \citenamefont
  {Saridakis}(2024)}]{Tsilioukas:2024pos}%
  \BibitemOpen
  \bibfield  {author} {\bibinfo {author} {\bibfnamefont {S.~A.}\ \bibnamefont
  {Tsilioukas}}\ and\ \bibinfo {author} {\bibfnamefont {E.~N.}\ \bibnamefont
  {Saridakis}},\ }\bibfield  {title} {\bibinfo {title} {{Dark Energy from
  topology change at the foam level}},\ }\href
  {https://doi.org/10.22323/1.463.0182} {\bibfield  {journal} {\bibinfo
  {journal} {PoS}\ }\textbf {\bibinfo {volume} {CORFU2023}},\ \bibinfo {pages}
  {182} (\bibinfo {year} {2024})}\BibitemShut {NoStop}%
\bibitem [{\citenamefont {Anagnostopoulos}\ \emph {et~al.}(2026)\citenamefont
  {Anagnostopoulos}, \citenamefont {Tsilioukas},\ and\ \citenamefont
  {Saridakis}}]{Anagnostopoulos:2025tax}%
  \BibitemOpen
  \bibfield  {author} {\bibinfo {author} {\bibfnamefont {F.~K.}\ \bibnamefont
  {Anagnostopoulos}}, \bibinfo {author} {\bibfnamefont {S.~A.}\ \bibnamefont
  {Tsilioukas}},\ and\ \bibinfo {author} {\bibfnamefont {E.~N.}\ \bibnamefont
  {Saridakis}},\ }\bibfield  {title} {\bibinfo {title} {{Topological dark
  energy from spacetime foam: A challenge for {\ensuremath{\Lambda}}CDM}},\
  }\href {https://doi.org/10.1016/j.physletb.2026.140626} {\bibfield  {journal}
  {\bibinfo  {journal} {Phys. Lett. B}\ }\textbf {\bibinfo {volume} {879}},\
  \bibinfo {pages} {140626} (\bibinfo {year} {2026})},\ \Eprint
  {https://arxiv.org/abs/2507.18389} {arXiv:2507.18389 [gr-qc]} \BibitemShut
  {NoStop}%
\bibitem [{\citenamefont {Jacobson}(1995)}]{Jacobson:1995ab}%
  \BibitemOpen
  \bibfield  {author} {\bibinfo {author} {\bibfnamefont {T.}~\bibnamefont
  {Jacobson}},\ }\bibfield  {title} {\bibinfo {title} {{Thermodynamics of
  space-time: The Einstein equation of state}},\ }\href
  {https://doi.org/10.1103/PhysRevLett.75.1260} {\bibfield  {journal} {\bibinfo
   {journal} {Phys. Rev. Lett.}\ }\textbf {\bibinfo {volume} {75}},\ \bibinfo
  {pages} {1260} (\bibinfo {year} {1995})},\ \Eprint
  {https://arxiv.org/abs/gr-qc/9504004} {arXiv:gr-qc/9504004} \BibitemShut
  {NoStop}%
\bibitem [{\citenamefont {Cai}\ and\ \citenamefont {Kim}(2005)}]{Cai:2005ra}%
  \BibitemOpen
  \bibfield  {author} {\bibinfo {author} {\bibfnamefont {R.-G.}\ \bibnamefont
  {Cai}}\ and\ \bibinfo {author} {\bibfnamefont {S.~P.}\ \bibnamefont {Kim}},\
  }\bibfield  {title} {\bibinfo {title} {{First law of thermodynamics and
  Friedmann equations of Friedmann-Robertson-Walker universe}},\ }\href
  {https://doi.org/10.1088/1126-6708/2005/02/050} {\bibfield  {journal}
  {\bibinfo  {journal} {JHEP}\ }\textbf {\bibinfo {volume} {2005}}\bibfield
  {number} {\bibinfo  {number} { (02)},\ \bibinfo {pages} {050}},\ }\Eprint
  {https://arxiv.org/abs/hep-th/0501055} {arXiv:hep-th/0501055} \BibitemShut
  {NoStop}%
\bibitem [{\citenamefont {Wald}(1993)}]{Wald:1993nt}%
  \BibitemOpen
  \bibfield  {author} {\bibinfo {author} {\bibfnamefont {R.~M.}\ \bibnamefont
  {Wald}},\ }\bibfield  {title} {\bibinfo {title} {{Black hole entropy is the
  Noether charge}},\ }\href {https://doi.org/10.1103/PhysRevD.48.R3427}
  {\bibfield  {journal} {\bibinfo  {journal} {Phys. Rev. D}\ }\textbf {\bibinfo
  {volume} {48}},\ \bibinfo {pages} {R3427} (\bibinfo {year} {1993})},\ \Eprint
  {https://arxiv.org/abs/gr-qc/9307038} {arXiv:gr-qc/9307038} \BibitemShut
  {NoStop}%
\bibitem [{\citenamefont {Tsilioukas}\ \emph {et~al.}(2025)\citenamefont
  {Tsilioukas}, \citenamefont {Petropoulos},\ and\ \citenamefont
  {Saridakis}}]{Tsilioukas:2024seh}%
  \BibitemOpen
  \bibfield  {author} {\bibinfo {author} {\bibfnamefont {S.~A.}\ \bibnamefont
  {Tsilioukas}}, \bibinfo {author} {\bibfnamefont {N.}~\bibnamefont
  {Petropoulos}},\ and\ \bibinfo {author} {\bibfnamefont {E.~N.}\ \bibnamefont
  {Saridakis}},\ }\bibfield  {title} {\bibinfo {title} {{Topological dark
  energy from black-hole formations and mergers through the
  gravity-thermodynamics approach}},\ }\href
  {https://doi.org/10.1103/PhysRevD.111.103514} {\bibfield  {journal} {\bibinfo
   {journal} {Phys. Rev. D}\ }\textbf {\bibinfo {volume} {111}},\ \bibinfo
  {pages} {103514} (\bibinfo {year} {2025})},\ \Eprint
  {https://arxiv.org/abs/2412.21146} {arXiv:2412.21146 [gr-qc]} \BibitemShut
  {NoStop}%
\bibitem [{\citenamefont {Petronikolou}\ \emph {et~al.}(2026)\citenamefont
  {Petronikolou}, \citenamefont {Anagnostopoulos}, \citenamefont {Tsilioukas},
  \citenamefont {Basilakos},\ and\ \citenamefont
  {Saridakis}}]{Petronikolou:2025mlm}%
  \BibitemOpen
  \bibfield  {author} {\bibinfo {author} {\bibfnamefont {M.}~\bibnamefont
  {Petronikolou}}, \bibinfo {author} {\bibfnamefont {F.~K.}\ \bibnamefont
  {Anagnostopoulos}}, \bibinfo {author} {\bibfnamefont {S.~A.}\ \bibnamefont
  {Tsilioukas}}, \bibinfo {author} {\bibfnamefont {S.}~\bibnamefont
  {Basilakos}},\ and\ \bibinfo {author} {\bibfnamefont {E.~N.}\ \bibnamefont
  {Saridakis}},\ }\bibfield  {title} {\bibinfo {title} {{Observational
  implications of Wald-Gauss-Bonnet topological dark energy}},\ }\href
  {https://doi.org/10.1016/j.jheap.2026.100668} {\bibfield  {journal} {\bibinfo
   {journal} {JHEAp}\ }\textbf {\bibinfo {volume} {54}},\ \bibinfo {pages}
  {100668} (\bibinfo {year} {2026})},\ \Eprint
  {https://arxiv.org/abs/2501.15927} {arXiv:2501.15927 [gr-qc]} \BibitemShut
  {NoStop}%
\bibitem [{\citenamefont {Tsilioukas}\ \emph {et~al.}(2026)\citenamefont
  {Tsilioukas}, \citenamefont {Anagnostopoulos}, \citenamefont {Basilakos},
  \citenamefont {Paliathanasis},\ and\ \citenamefont
  {Saridakis}}]{Tsilioukas:2026gvy}%
  \BibitemOpen
  \bibfield  {author} {\bibinfo {author} {\bibfnamefont {S.~A.}\ \bibnamefont
  {Tsilioukas}}, \bibinfo {author} {\bibfnamefont {F.~K.}\ \bibnamefont
  {Anagnostopoulos}}, \bibinfo {author} {\bibfnamefont {S.}~\bibnamefont
  {Basilakos}}, \bibinfo {author} {\bibfnamefont {A.}~\bibnamefont
  {Paliathanasis}},\ and\ \bibinfo {author} {\bibfnamefont {E.~N.}\
  \bibnamefont {Saridakis}},\ }\bibfield  {title} {\bibinfo {title} {{Early-
  and late-time constraints on Wald-Gauss-Bonnet topological dark energy and
  implications for the $H_0$ and $S_8$ tensions}},\ }\href
  {https://doi.org/10.1103/c7gl-s81n} {\bibfield  {journal} {\bibinfo
  {journal} {Phys. Rev. D}\ }\textbf {\bibinfo {volume} {114}},\ \bibinfo
  {pages} {104067} (\bibinfo {year} {2026})},\ \Eprint
  {https://arxiv.org/abs/2607.26101} {arXiv:2607.26101 [gr-qc]} \BibitemShut
  {NoStop}%
\bibitem [{\citenamefont {Saridakis}\ \emph {et~al.}(2026)\citenamefont
  {Saridakis}, \citenamefont {Luciano}, \citenamefont {Lymperis},\ and\
  \citenamefont {Telali}}]{Saridakis:2026vxo}%
  \BibitemOpen
  \bibfield  {author} {\bibinfo {author} {\bibfnamefont {E.~N.}\ \bibnamefont
  {Saridakis}}, \bibinfo {author} {\bibfnamefont {G.~G.}\ \bibnamefont
  {Luciano}}, \bibinfo {author} {\bibfnamefont {A.}~\bibnamefont {Lymperis}},\
  and\ \bibinfo {author} {\bibfnamefont {E.~C.}\ \bibnamefont {Telali}},\
  }\bibfield  {title} {\bibinfo {title} {{Entropy applications in cosmology:
  spacetime thermodynamics, holographic dark energy, entropic gravity and
  beyond - a review}},\ }\href@noop {} {\  (\bibinfo {year} {2026})},\ \Eprint
  {https://arxiv.org/abs/2609.28331} {arXiv:2609.28331 [astro-ph.CO]}
  \BibitemShut {NoStop}%
\bibitem [{\citenamefont {Geroch}(1967)}]{Geroch:1967fs}%
  \BibitemOpen
  \bibfield  {author} {\bibinfo {author} {\bibfnamefont {R.~P.}\ \bibnamefont
  {Geroch}},\ }\bibfield  {title} {\bibinfo {title} {{Topology in general
  relativity}},\ }\href {https://doi.org/10.1063/1.1705276} {\bibfield
  {journal} {\bibinfo  {journal} {J. Math. Phys.}\ }\textbf {\bibinfo {volume}
  {8}},\ \bibinfo {pages} {782} (\bibinfo {year} {1967})}\BibitemShut {NoStop}%
\bibitem [{\citenamefont {Sorkin}(1997)}]{Sorkin:1997gi}%
  \BibitemOpen
  \bibfield  {author} {\bibinfo {author} {\bibfnamefont {R.~D.}\ \bibnamefont
  {Sorkin}},\ }\bibfield  {title} {\bibinfo {title} {{Forks in the road, on the
  way to quantum gravity}},\ }\href {https://doi.org/10.1007/BF02435709}
  {\bibfield  {journal} {\bibinfo  {journal} {Int. J. Theor. Phys.}\ }\textbf
  {\bibinfo {volume} {36}},\ \bibinfo {pages} {2759} (\bibinfo {year}
  {1997})},\ \Eprint {https://arxiv.org/abs/gr-qc/9706002}
  {arXiv:gr-qc/9706002} \BibitemShut {NoStop}%
\bibitem [{\citenamefont {Bombelli}\ \emph {et~al.}(1987)\citenamefont
  {Bombelli}, \citenamefont {Lee}, \citenamefont {Meyer},\ and\ \citenamefont
  {Sorkin}}]{Bombelli:1987aa}%
  \BibitemOpen
  \bibfield  {author} {\bibinfo {author} {\bibfnamefont {L.}~\bibnamefont
  {Bombelli}}, \bibinfo {author} {\bibfnamefont {J.}~\bibnamefont {Lee}},
  \bibinfo {author} {\bibfnamefont {D.}~\bibnamefont {Meyer}},\ and\ \bibinfo
  {author} {\bibfnamefont {R.}~\bibnamefont {Sorkin}},\ }\bibfield  {title}
  {\bibinfo {title} {{Space-Time as a Causal Set}},\ }\href
  {https://doi.org/10.1103/PhysRevLett.59.521} {\bibfield  {journal} {\bibinfo
  {journal} {Phys. Rev. Lett.}\ }\textbf {\bibinfo {volume} {59}},\ \bibinfo
  {pages} {521} (\bibinfo {year} {1987})}\BibitemShut {NoStop}%
\bibitem [{\citenamefont {Surya}(2019)}]{Surya:2019ndm}%
  \BibitemOpen
  \bibfield  {author} {\bibinfo {author} {\bibfnamefont {S.}~\bibnamefont
  {Surya}},\ }\bibfield  {title} {\bibinfo {title} {{The causal set approach to
  quantum gravity}},\ }\href {https://doi.org/10.1007/s41114-019-0023-1}
  {\bibfield  {journal} {\bibinfo  {journal} {Living Rev. Rel.}\ }\textbf
  {\bibinfo {volume} {22}},\ \bibinfo {pages} {5} (\bibinfo {year} {2019})},\
  \Eprint {https://arxiv.org/abs/1903.11544} {arXiv:1903.11544 [gr-qc]}
  \BibitemShut {NoStop}%
\bibitem [{\citenamefont {Sorkin}(1994)}]{Sorkin:1990bh}%
  \BibitemOpen
  \bibfield  {author} {\bibinfo {author} {\bibfnamefont {R.~D.}\ \bibnamefont
  {Sorkin}},\ }\bibfield  {title} {\bibinfo {title} {{On the Role of Time in
  the Sum Over Histories Framework for Gravity}},\ }\href
  {https://doi.org/10.1007/BF00670514} {\bibfield  {journal} {\bibinfo
  {journal} {Int. J. Theor. Phys.}\ }\textbf {\bibinfo {volume} {33}},\
  \bibinfo {pages} {523} (\bibinfo {year} {1994})}\BibitemShut {NoStop}%
\bibitem [{\citenamefont {Ahmed}\ \emph {et~al.}(2004)\citenamefont {Ahmed},
  \citenamefont {Dodelson}, \citenamefont {Greene},\ and\ \citenamefont
  {Sorkin}}]{Ahmed:2002mj}%
  \BibitemOpen
  \bibfield  {author} {\bibinfo {author} {\bibfnamefont {M.}~\bibnamefont
  {Ahmed}}, \bibinfo {author} {\bibfnamefont {S.}~\bibnamefont {Dodelson}},
  \bibinfo {author} {\bibfnamefont {P.~B.}\ \bibnamefont {Greene}},\ and\
  \bibinfo {author} {\bibfnamefont {R.}~\bibnamefont {Sorkin}},\ }\bibfield
  {title} {\bibinfo {title} {{Everpresent lambda}},\ }\href
  {https://doi.org/10.1103/PhysRevD.69.103523} {\bibfield  {journal} {\bibinfo
  {journal} {Phys. Rev. D}\ }\textbf {\bibinfo {volume} {69}},\ \bibinfo
  {pages} {103523} (\bibinfo {year} {2004})},\ \Eprint
  {https://arxiv.org/abs/astro-ph/0209274} {arXiv:astro-ph/0209274}
  \BibitemShut {NoStop}%
\bibitem [{\citenamefont
  {Tsilioukas}(2026{\natexlab{a}})}]{Tsilioukas:2026xvc}%
  \BibitemOpen
  \bibfield  {author} {\bibinfo {author} {\bibfnamefont {S.~A.}\ \bibnamefont
  {Tsilioukas}},\ }\href@noop {} {\bibinfo {title} {{Topology change and the
  Gauss Bonnet term in causal set theory: the sign of the cosmological term and
  the axion decay constant}}} (\bibinfo {year} {2026}{\natexlab{a}}),\ \Eprint
  {https://arxiv.org/abs/2611.06102} {arXiv:2611.06102 [gr-qc]} \BibitemShut
  {NoStop}%
\bibitem [{\citenamefont {Abbott}\ \emph
  {et~al.}(2017{\natexlab{a}})\citenamefont {Abbott} \emph
  {et~al.}}]{LIGOScientific:2017vwq}%
  \BibitemOpen
  \bibfield  {author} {\bibinfo {author} {\bibfnamefont {B.~P.}\ \bibnamefont
  {Abbott}} \emph {et~al.} (\bibinfo {collaboration} {LIGO Scientific,
  Virgo}),\ }\bibfield  {title} {\bibinfo {title} {{GW170817: Observation of
  Gravitational Waves from a Binary Neutron Star Inspiral}},\ }\href
  {https://doi.org/10.1103/PhysRevLett.119.161101} {\bibfield  {journal}
  {\bibinfo  {journal} {Phys. Rev. Lett.}\ }\textbf {\bibinfo {volume} {119}},\
  \bibinfo {pages} {161101} (\bibinfo {year} {2017}{\natexlab{a}})},\ \Eprint
  {https://arxiv.org/abs/1710.05832} {arXiv:1710.05832 [gr-qc]} \BibitemShut
  {NoStop}%
\bibitem [{\citenamefont {Abbott}\ \emph
  {et~al.}(2017{\natexlab{b}})\citenamefont {Abbott} \emph
  {et~al.}}]{LIGOScientific:2017zic}%
  \BibitemOpen
  \bibfield  {author} {\bibinfo {author} {\bibfnamefont {B.~P.}\ \bibnamefont
  {Abbott}} \emph {et~al.} (\bibinfo {collaboration} {LIGO Scientific, Virgo,
  Fermi-GBM, INTEGRAL}),\ }\bibfield  {title} {\bibinfo {title} {{Gravitational
  Waves and Gamma-rays from a Binary Neutron Star Merger: GW170817 and GRB
  170817A}},\ }\href {https://doi.org/10.3847/2041-8213/aa920c} {\bibfield
  {journal} {\bibinfo  {journal} {Astrophys. J. Lett.}\ }\textbf {\bibinfo
  {volume} {848}},\ \bibinfo {pages} {L13} (\bibinfo {year}
  {2017}{\natexlab{b}})},\ \Eprint {https://arxiv.org/abs/1710.05834}
  {arXiv:1710.05834 [astro-ph.HE]} \BibitemShut {NoStop}%
\bibitem [{\citenamefont {Wang}\ \emph {et~al.}(2025)\citenamefont {Wang},
  \citenamefont {Yan}, \citenamefont {Zhu},\ and\ \citenamefont
  {Zhao}}]{Wang:2025liv}%
  \BibitemOpen
  \bibfield  {author} {\bibinfo {author} {\bibfnamefont {Q.}~\bibnamefont
  {Wang}}, \bibinfo {author} {\bibfnamefont {J.-M.}\ \bibnamefont {Yan}},
  \bibinfo {author} {\bibfnamefont {T.}~\bibnamefont {Zhu}},\ and\ \bibinfo
  {author} {\bibfnamefont {W.}~\bibnamefont {Zhao}},\ }\bibfield  {title}
  {\bibinfo {title} {{Modified gravitational wave propagations in linearized
  gravity with Lorentz and diffeomorphism violations and their gravitational
  wave constraints}},\ }\href {https://doi.org/10.1103/PhysRevD.111.084064}
  {\bibfield  {journal} {\bibinfo  {journal} {Phys. Rev. D}\ }\textbf {\bibinfo
  {volume} {111}},\ \bibinfo {pages} {084064} (\bibinfo {year} {2025})},\
  \Eprint {https://arxiv.org/abs/2501.11956} {arXiv:2501.11956 [gr-qc]}
  \BibitemShut {NoStop}%
\bibitem [{\citenamefont {Cai}\ \emph {et~al.}(2018)\citenamefont {Cai},
  \citenamefont {Li}, \citenamefont {Saridakis},\ and\ \citenamefont
  {Xue}}]{Cai:2018rzd}%
  \BibitemOpen
  \bibfield  {author} {\bibinfo {author} {\bibfnamefont {Y.-F.}\ \bibnamefont
  {Cai}}, \bibinfo {author} {\bibfnamefont {C.}~\bibnamefont {Li}}, \bibinfo
  {author} {\bibfnamefont {E.~N.}\ \bibnamefont {Saridakis}},\ and\ \bibinfo
  {author} {\bibfnamefont {L.}~\bibnamefont {Xue}},\ }\bibfield  {title}
  {\bibinfo {title} {{$f(T)$ gravity after GW170817 and GRB170817A}},\ }\href
  {https://doi.org/10.1103/PhysRevD.97.103513} {\bibfield  {journal} {\bibinfo
  {journal} {Phys. Rev. D}\ }\textbf {\bibinfo {volume} {97}},\ \bibinfo
  {pages} {103513} (\bibinfo {year} {2018})},\ \Eprint
  {https://arxiv.org/abs/1801.05827} {arXiv:1801.05827 [gr-qc]} \BibitemShut
  {NoStop}%
\bibitem [{\citenamefont {Nunes}\ \emph {et~al.}(2018)\citenamefont {Nunes},
  \citenamefont {Pan},\ and\ \citenamefont {Saridakis}}]{Nunes:2018evm}%
  \BibitemOpen
  \bibfield  {author} {\bibinfo {author} {\bibfnamefont {R.~C.}\ \bibnamefont
  {Nunes}}, \bibinfo {author} {\bibfnamefont {S.}~\bibnamefont {Pan}},\ and\
  \bibinfo {author} {\bibfnamefont {E.~N.}\ \bibnamefont {Saridakis}},\
  }\bibfield  {title} {\bibinfo {title} {{New observational constraints on
  $f(T)$ gravity through gravitational-wave astronomy}},\ }\href
  {https://doi.org/10.1103/PhysRevD.98.104055} {\bibfield  {journal} {\bibinfo
  {journal} {Phys. Rev. D}\ }\textbf {\bibinfo {volume} {98}},\ \bibinfo
  {pages} {104055} (\bibinfo {year} {2018})},\ \Eprint
  {https://arxiv.org/abs/1810.03942} {arXiv:1810.03942 [gr-qc]} \BibitemShut
  {NoStop}%
\bibitem [{\citenamefont {Punturo}\ \emph {et~al.}(2010)\citenamefont {Punturo}
  \emph {et~al.}}]{Punturo:2010zz}%
  \BibitemOpen
  \bibfield  {author} {\bibinfo {author} {\bibfnamefont {M.}~\bibnamefont
  {Punturo}} \emph {et~al.},\ }\bibfield  {title} {\bibinfo {title} {{The
  Einstein Telescope: A third-generation gravitational wave observatory}},\
  }\href {https://doi.org/10.1088/0264-9381/27/19/194002} {\bibfield  {journal}
  {\bibinfo  {journal} {Class. Quant. Grav.}\ }\textbf {\bibinfo {volume}
  {27}},\ \bibinfo {pages} {194002} (\bibinfo {year} {2010})}\BibitemShut
  {NoStop}%
\bibitem [{\citenamefont {Amaro-Seoane}\ \emph {et~al.}(2017)\citenamefont
  {Amaro-Seoane} \emph {et~al.}}]{LISA:2017pwj}%
  \BibitemOpen
  \bibfield  {author} {\bibinfo {author} {\bibfnamefont {P.}~\bibnamefont
  {Amaro-Seoane}} \emph {et~al.} (\bibinfo {collaboration} {LISA}),\
  }\href@noop {} {\bibinfo {title} {{Laser Interferometer Space Antenna}}}
  (\bibinfo {year} {2017}),\ \Eprint {https://arxiv.org/abs/1702.00786}
  {arXiv:1702.00786 [astro-ph.IM]} \BibitemShut {NoStop}%
\bibitem [{\citenamefont {Bombelli}\ \emph {et~al.}(2009)\citenamefont
  {Bombelli}, \citenamefont {Henson},\ and\ \citenamefont
  {Sorkin}}]{Bombelli:2006nm}%
  \BibitemOpen
  \bibfield  {author} {\bibinfo {author} {\bibfnamefont {L.}~\bibnamefont
  {Bombelli}}, \bibinfo {author} {\bibfnamefont {J.}~\bibnamefont {Henson}},\
  and\ \bibinfo {author} {\bibfnamefont {R.~D.}\ \bibnamefont {Sorkin}},\
  }\bibfield  {title} {\bibinfo {title} {{Discreteness without symmetry
  breaking: A Theorem}},\ }\href {https://doi.org/10.1142/S0217732309031958}
  {\bibfield  {journal} {\bibinfo  {journal} {Mod. Phys. Lett. A}\ }\textbf
  {\bibinfo {volume} {24}},\ \bibinfo {pages} {2579} (\bibinfo {year}
  {2009})},\ \Eprint {https://arxiv.org/abs/gr-qc/0605006}
  {arXiv:gr-qc/0605006} \BibitemShut {NoStop}%
\bibitem [{\citenamefont {Sorkin}(2009)}]{Sorkin:2007qi}%
  \BibitemOpen
  \bibfield  {author} {\bibinfo {author} {\bibfnamefont {R.~D.}\ \bibnamefont
  {Sorkin}},\ }\bibfield  {title} {\bibinfo {title} {{Does locality fail at
  intermediate length-scales}},\ }in\ \href
  {https://doi.org/10.1017/CBO9780511575549.004} {\emph {\bibinfo {booktitle}
  {{Approaches to Quantum Gravity}}}},\ \bibinfo {editor} {edited by\ \bibinfo
  {editor} {\bibfnamefont {D.}~\bibnamefont {Oriti}}}\ (\bibinfo  {publisher}
  {Cambridge University Press},\ \bibinfo {address} {Cambridge},\ \bibinfo
  {year} {2009})\ pp.\ \bibinfo {pages} {26--43},\ \Eprint
  {https://arxiv.org/abs/gr-qc/0703099} {arXiv:gr-qc/0703099} \BibitemShut
  {NoStop}%
\bibitem [{\citenamefont {Dowker}\ \emph {et~al.}(2004)\citenamefont {Dowker},
  \citenamefont {Henson},\ and\ \citenamefont {Sorkin}}]{Dowker:2003hb}%
  \BibitemOpen
  \bibfield  {author} {\bibinfo {author} {\bibfnamefont {F.}~\bibnamefont
  {Dowker}}, \bibinfo {author} {\bibfnamefont {J.}~\bibnamefont {Henson}},\
  and\ \bibinfo {author} {\bibfnamefont {R.~D.}\ \bibnamefont {Sorkin}},\
  }\bibfield  {title} {\bibinfo {title} {{Quantum gravity phenomenology,
  Lorentz invariance and discreteness}},\ }\href
  {https://doi.org/10.1142/S0217732304015026} {\bibfield  {journal} {\bibinfo
  {journal} {Mod. Phys. Lett. A}\ }\textbf {\bibinfo {volume} {19}},\ \bibinfo
  {pages} {1829} (\bibinfo {year} {2004})},\ \Eprint
  {https://arxiv.org/abs/gr-qc/0311055} {arXiv:gr-qc/0311055} \BibitemShut
  {NoStop}%
\bibitem [{\citenamefont {Philpott}\ \emph {et~al.}(2009)\citenamefont
  {Philpott}, \citenamefont {Dowker},\ and\ \citenamefont
  {Sorkin}}]{Philpott:2008vd}%
  \BibitemOpen
  \bibfield  {author} {\bibinfo {author} {\bibfnamefont {L.}~\bibnamefont
  {Philpott}}, \bibinfo {author} {\bibfnamefont {F.}~\bibnamefont {Dowker}},\
  and\ \bibinfo {author} {\bibfnamefont {R.~D.}\ \bibnamefont {Sorkin}},\
  }\bibfield  {title} {\bibinfo {title} {{Energy-momentum diffusion from
  spacetime discreteness}},\ }\href
  {https://doi.org/10.1103/PhysRevD.79.124047} {\bibfield  {journal} {\bibinfo
  {journal} {Phys. Rev. D}\ }\textbf {\bibinfo {volume} {79}},\ \bibinfo
  {pages} {124047} (\bibinfo {year} {2009})},\ \Eprint
  {https://arxiv.org/abs/0810.5591} {arXiv:0810.5591 [gr-qc]} \BibitemShut
  {NoStop}%
\bibitem [{\citenamefont {Kaloper}\ and\ \citenamefont
  {Mattingly}(2006)}]{Kaloper:2006pj}%
  \BibitemOpen
  \bibfield  {author} {\bibinfo {author} {\bibfnamefont {N.}~\bibnamefont
  {Kaloper}}\ and\ \bibinfo {author} {\bibfnamefont {D.}~\bibnamefont
  {Mattingly}},\ }\bibfield  {title} {\bibinfo {title} {{Low energy bounds on
  Poincare violation in causal set theory}},\ }\href
  {https://doi.org/10.1103/PhysRevD.74.106001} {\bibfield  {journal} {\bibinfo
  {journal} {Phys. Rev. D}\ }\textbf {\bibinfo {volume} {74}},\ \bibinfo
  {pages} {106001} (\bibinfo {year} {2006})},\ \Eprint
  {https://arxiv.org/abs/astro-ph/0607485} {arXiv:astro-ph/0607485}
  \BibitemShut {NoStop}%
\bibitem [{\citenamefont {Albertini}\ \emph {et~al.}(2025)\citenamefont
  {Albertini}, \citenamefont {Nasiri},\ and\ \citenamefont
  {Panella}}]{Albertini:2024sdm}%
  \BibitemOpen
  \bibfield  {author} {\bibinfo {author} {\bibfnamefont {E.}~\bibnamefont
  {Albertini}}, \bibinfo {author} {\bibfnamefont {A.}~\bibnamefont {Nasiri}},\
  and\ \bibinfo {author} {\bibfnamefont {E.}~\bibnamefont {Panella}},\
  }\bibfield  {title} {\bibinfo {title} {{Stochastic dark matter: Covariant
  Brownian motion from Planckian discreteness}},\ }\href
  {https://doi.org/10.1103/PhysRevD.111.023514} {\bibfield  {journal} {\bibinfo
   {journal} {Phys. Rev. D}\ }\textbf {\bibinfo {volume} {111}},\ \bibinfo
  {pages} {023514} (\bibinfo {year} {2025})},\ \Eprint
  {https://arxiv.org/abs/2409.02188} {arXiv:2409.02188 [gr-qc]} \BibitemShut
  {NoStop}%
\bibitem [{\citenamefont {Mentasti}\ and\ \citenamefont
  {Nasiri}(2026)}]{Mentasti:2025cov}%
  \BibitemOpen
  \bibfield  {author} {\bibinfo {author} {\bibfnamefont {G.}~\bibnamefont
  {Mentasti}}\ and\ \bibinfo {author} {\bibfnamefont {A.}~\bibnamefont
  {Nasiri}},\ }\bibfield  {title} {\bibinfo {title} {{Bounds on the covariant
  diffusion and drift parameters from the stochastic GW background using
  LISA}},\ }\href {https://doi.org/10.1103/wkyz-8yy5} {\bibfield  {journal}
  {\bibinfo  {journal} {Phys. Rev. D}\ }\textbf {\bibinfo {volume} {113}},\
  \bibinfo {pages} {084043} (\bibinfo {year} {2026})},\ \Eprint
  {https://arxiv.org/abs/2505.24620} {arXiv:2505.24620 [gr-qc]} \BibitemShut
  {NoStop}%
\bibitem [{\citenamefont {Johnston}(2008)}]{Johnston:2008za}%
  \BibitemOpen
  \bibfield  {author} {\bibinfo {author} {\bibfnamefont {S.}~\bibnamefont
  {Johnston}},\ }\bibfield  {title} {\bibinfo {title} {{Particle propagators on
  discrete spacetime}},\ }\href
  {https://doi.org/10.1088/0264-9381/25/20/202001} {\bibfield  {journal}
  {\bibinfo  {journal} {Class. Quant. Grav.}\ }\textbf {\bibinfo {volume}
  {25}},\ \bibinfo {pages} {202001} (\bibinfo {year} {2008})},\ \Eprint
  {https://arxiv.org/abs/0806.3083} {arXiv:0806.3083 [hep-th]} \BibitemShut
  {NoStop}%
\bibitem [{\citenamefont {Hinrichsen}\ and\ \citenamefont
  {Kastrati}(2026)}]{Hinrichsen:2026lnk}%
  \BibitemOpen
  \bibfield  {author} {\bibinfo {author} {\bibfnamefont {H.}~\bibnamefont
  {Hinrichsen}}\ and\ \bibinfo {author} {\bibfnamefont {A.}~\bibnamefont
  {Kastrati}},\ }\bibfield  {title} {\bibinfo {title} {{Link-based causal set
  propagators in $1+1$ dimensions}},\ }\href
  {https://doi.org/10.1103/wc7j-fz7y} {\bibfield  {journal} {\bibinfo
  {journal} {Phys. Rev. D}\ }\textbf {\bibinfo {volume} {114}},\ \bibinfo
  {pages} {036016} (\bibinfo {year} {2026})},\ \Eprint
  {https://arxiv.org/abs/2604.24812} {arXiv:2604.24812 [gr-qc]} \BibitemShut
  {NoStop}%
\bibitem [{\citenamefont {Benincasa}\ and\ \citenamefont
  {Dowker}(2010)}]{Benincasa:2010ac}%
  \BibitemOpen
  \bibfield  {author} {\bibinfo {author} {\bibfnamefont {D.~M.~T.}\
  \bibnamefont {Benincasa}}\ and\ \bibinfo {author} {\bibfnamefont
  {F.}~\bibnamefont {Dowker}},\ }\bibfield  {title} {\bibinfo {title} {{The
  Scalar Curvature of a Causal Set}},\ }\href
  {https://doi.org/10.1103/PhysRevLett.104.181301} {\bibfield  {journal}
  {\bibinfo  {journal} {Phys. Rev. Lett.}\ }\textbf {\bibinfo {volume} {104}},\
  \bibinfo {pages} {181301} (\bibinfo {year} {2010})},\ \Eprint
  {https://arxiv.org/abs/1001.2725} {arXiv:1001.2725 [gr-qc]} \BibitemShut
  {NoStop}%
\bibitem [{\citenamefont {Dowker}\ and\ \citenamefont
  {Glaser}(2013)}]{Dowker:2013vba}%
  \BibitemOpen
  \bibfield  {author} {\bibinfo {author} {\bibfnamefont {F.}~\bibnamefont
  {Dowker}}\ and\ \bibinfo {author} {\bibfnamefont {L.}~\bibnamefont
  {Glaser}},\ }\bibfield  {title} {\bibinfo {title} {{Causal set d'Alembertians
  for various dimensions}},\ }\href
  {https://doi.org/10.1088/0264-9381/30/19/195016} {\bibfield  {journal}
  {\bibinfo  {journal} {Class. Quant. Grav.}\ }\textbf {\bibinfo {volume}
  {30}},\ \bibinfo {pages} {195016} (\bibinfo {year} {2013})},\ \Eprint
  {https://arxiv.org/abs/1305.2588} {arXiv:1305.2588 [gr-qc]} \BibitemShut
  {NoStop}%
\bibitem [{\citenamefont {Aslanbeigi}\ \emph {et~al.}(2014)\citenamefont
  {Aslanbeigi}, \citenamefont {Saravani},\ and\ \citenamefont
  {Sorkin}}]{Aslanbeigi:2014zva}%
  \BibitemOpen
  \bibfield  {author} {\bibinfo {author} {\bibfnamefont {S.}~\bibnamefont
  {Aslanbeigi}}, \bibinfo {author} {\bibfnamefont {M.}~\bibnamefont
  {Saravani}},\ and\ \bibinfo {author} {\bibfnamefont {R.~D.}\ \bibnamefont
  {Sorkin}},\ }\bibfield  {title} {\bibinfo {title} {{Generalized causal set
  d'Alembertians}},\ }\href {https://doi.org/10.1007/JHEP06(2014)024}
  {\bibfield  {journal} {\bibinfo  {journal} {JHEP}\ }\textbf {\bibinfo
  {volume} {2014}}\bibfield  {number} {\bibinfo  {number} { (06)},\ \bibinfo
  {pages} {024}},\ }\Eprint {https://arxiv.org/abs/1403.1622} {arXiv:1403.1622
  [hep-th]} \BibitemShut {NoStop}%
\bibitem [{\citenamefont {Bogu{\~n}{\'a}}\ and\ \citenamefont
  {Krioukov}(2026)}]{Boguna:2025loc}%
  \BibitemOpen
  \bibfield  {author} {\bibinfo {author} {\bibfnamefont {M.}~\bibnamefont
  {Bogu{\~n}{\'a}}}\ and\ \bibinfo {author} {\bibfnamefont {D.}~\bibnamefont
  {Krioukov}},\ }\bibfield  {title} {\bibinfo {title} {{Local d'Alembertian for
  causal sets}},\ }\href {https://doi.org/10.1103/np89-qzjp} {\bibfield
  {journal} {\bibinfo  {journal} {Phys. Rev. D}\ }\textbf {\bibinfo {volume}
  {113}},\ \bibinfo {pages} {024046} (\bibinfo {year} {2026})},\ \Eprint
  {https://arxiv.org/abs/2506.18745} {arXiv:2506.18745 [gr-qc]} \BibitemShut
  {NoStop}%
\bibitem [{\citenamefont {Moradi}\ \emph {et~al.}(2025)\citenamefont {Moradi},
  \citenamefont {Yazdi},\ and\ \citenamefont {Zilh{\~a}o}}]{Moradi:2024fluc}%
  \BibitemOpen
  \bibfield  {author} {\bibinfo {author} {\bibfnamefont {H.}~\bibnamefont
  {Moradi}}, \bibinfo {author} {\bibfnamefont {Y.~K.}\ \bibnamefont {Yazdi}},\
  and\ \bibinfo {author} {\bibfnamefont {M.}~\bibnamefont {Zilh{\~a}o}},\
  }\bibfield  {title} {\bibinfo {title} {{Fluctuations and Correlations in
  Causal Set Theory}},\ }\href {https://doi.org/10.1088/1361-6382/adacd4}
  {\bibfield  {journal} {\bibinfo  {journal} {Class. Quant. Grav.}\ }\textbf
  {\bibinfo {volume} {42}},\ \bibinfo {pages} {045017} (\bibinfo {year}
  {2025})},\ \Eprint {https://arxiv.org/abs/2407.03395} {arXiv:2407.03395
  [gr-qc]} \BibitemShut {NoStop}%
\bibitem [{\citenamefont {Dowker}\ \emph {et~al.}(2010)\citenamefont {Dowker},
  \citenamefont {Henson},\ and\ \citenamefont {Sorkin}}]{Dowker:2010pq}%
  \BibitemOpen
  \bibfield  {author} {\bibinfo {author} {\bibfnamefont {F.}~\bibnamefont
  {Dowker}}, \bibinfo {author} {\bibfnamefont {J.}~\bibnamefont {Henson}},\
  and\ \bibinfo {author} {\bibfnamefont {R.~D.}\ \bibnamefont {Sorkin}},\
  }\bibfield  {title} {\bibinfo {title} {{Discreteness and the transmission of
  light from distant sources}},\ }\href
  {https://doi.org/10.1103/PhysRevD.82.104048} {\bibfield  {journal} {\bibinfo
  {journal} {Phys. Rev. D}\ }\textbf {\bibinfo {volume} {82}},\ \bibinfo
  {pages} {104048} (\bibinfo {year} {2010})},\ \Eprint
  {https://arxiv.org/abs/1009.3058} {arXiv:1009.3058 [gr-qc]} \BibitemShut
  {NoStop}%
\bibitem [{\citenamefont {Revuz}\ and\ \citenamefont {Yor}(1999)}]{Revuz:1999}%
  \BibitemOpen
  \bibfield  {author} {\bibinfo {author} {\bibfnamefont {D.}~\bibnamefont
  {Revuz}}\ and\ \bibinfo {author} {\bibfnamefont {M.}~\bibnamefont {Yor}},\
  }\href {https://doi.org/10.1007/978-3-662-06400-9} {\emph {\bibinfo {title}
  {{Continuous Martingales and Brownian Motion}}}},\ \bibinfo {edition} {3rd}\
  ed.\ (\bibinfo  {publisher} {Springer},\ \bibinfo {address} {Berlin},\
  \bibinfo {year} {1999})\BibitemShut {NoStop}%
\bibitem [{\citenamefont {G{\"o}ing-Jaeschke}\ and\ \citenamefont
  {Yor}(2003)}]{GoingJaeschke:2003}%
  \BibitemOpen
  \bibfield  {author} {\bibinfo {author} {\bibfnamefont {A.}~\bibnamefont
  {G{\"o}ing-Jaeschke}}\ and\ \bibinfo {author} {\bibfnamefont
  {M.}~\bibnamefont {Yor}},\ }\bibfield  {title} {\bibinfo {title} {{A survey
  and some generalizations of Bessel processes}},\ }\href
  {https://doi.org/10.3150/bj/1068128980} {\bibfield  {journal} {\bibinfo
  {journal} {Bernoulli}\ }\textbf {\bibinfo {volume} {9}},\ \bibinfo {pages}
  {313} (\bibinfo {year} {2003})}\BibitemShut {NoStop}%
\bibitem [{\citenamefont {Kubo}(1954)}]{Kubo:1954}%
  \BibitemOpen
  \bibfield  {author} {\bibinfo {author} {\bibfnamefont {R.}~\bibnamefont
  {Kubo}},\ }\bibfield  {title} {\bibinfo {title} {{Note on the Stochastic
  Theory of Resonance Absorption}},\ }\href
  {https://doi.org/10.1143/JPSJ.9.935} {\bibfield  {journal} {\bibinfo
  {journal} {J. Phys. Soc. Jpn.}\ }\textbf {\bibinfo {volume} {9}},\ \bibinfo
  {pages} {935} (\bibinfo {year} {1954})}\BibitemShut {NoStop}%
\bibitem [{\citenamefont {Anderson}(1954)}]{Anderson:1954}%
  \BibitemOpen
  \bibfield  {author} {\bibinfo {author} {\bibfnamefont {P.~W.}\ \bibnamefont
  {Anderson}},\ }\bibfield  {title} {\bibinfo {title} {{A Mathematical Model
  for the Narrowing of Spectral Lines by Exchange or Motion}},\ }\href
  {https://doi.org/10.1143/JPSJ.9.316} {\bibfield  {journal} {\bibinfo
  {journal} {J. Phys. Soc. Jpn.}\ }\textbf {\bibinfo {volume} {9}},\ \bibinfo
  {pages} {316} (\bibinfo {year} {1954})}\BibitemShut {NoStop}%
\bibitem [{\citenamefont {Cang}\ and\ \citenamefont
  {Wang}(2025)}]{Cang:2025dec}%
  \BibitemOpen
  \bibfield  {author} {\bibinfo {author} {\bibfnamefont {H.}~\bibnamefont
  {Cang}}\ and\ \bibinfo {author} {\bibfnamefont {Y.}~\bibnamefont {Wang}},\
  }\href@noop {} {\bibinfo {title} {{Universality and Falsifiability of Quantum
  Spacetime Decoherence: A Gauge-Invariant Framework for Gravitational-Wave
  Phase Diffusion}}} (\bibinfo {year} {2025}),\ \Eprint
  {https://arxiv.org/abs/2512.02782} {arXiv:2512.02782 [gr-qc]} \BibitemShut
  {NoStop}%
\bibitem [{\citenamefont {Cantiello}\ \emph {et~al.}(2018)\citenamefont
  {Cantiello} \emph {et~al.}}]{Cantiello:2018ffy}%
  \BibitemOpen
  \bibfield  {author} {\bibinfo {author} {\bibfnamefont {M.}~\bibnamefont
  {Cantiello}} \emph {et~al.},\ }\bibfield  {title} {\bibinfo {title} {{A
  Precise Distance to the Host Galaxy of the Binary Neutron Star Merger
  GW170817 Using Surface Brightness Fluctuations}},\ }\href
  {https://doi.org/10.3847/2041-8213/aaad64} {\bibfield  {journal} {\bibinfo
  {journal} {Astrophys. J. Lett.}\ }\textbf {\bibinfo {volume} {854}},\
  \bibinfo {pages} {L31} (\bibinfo {year} {2018})},\ \Eprint
  {https://arxiv.org/abs/1801.06080} {arXiv:1801.06080 [astro-ph.GA]}
  \BibitemShut {NoStop}%
\bibitem [{\citenamefont {Yunes}\ and\ \citenamefont
  {Pretorius}(2009)}]{Yunes:2009ke}%
  \BibitemOpen
  \bibfield  {author} {\bibinfo {author} {\bibfnamefont {N.}~\bibnamefont
  {Yunes}}\ and\ \bibinfo {author} {\bibfnamefont {F.}~\bibnamefont
  {Pretorius}},\ }\bibfield  {title} {\bibinfo {title} {{Fundamental
  Theoretical Bias in Gravitational Wave Astrophysics and the Parameterized
  Post-Einsteinian Framework}},\ }\href
  {https://doi.org/10.1103/PhysRevD.80.122003} {\bibfield  {journal} {\bibinfo
  {journal} {Phys. Rev. D}\ }\textbf {\bibinfo {volume} {80}},\ \bibinfo
  {pages} {122003} (\bibinfo {year} {2009})},\ \Eprint
  {https://arxiv.org/abs/0909.3328} {arXiv:0909.3328 [gr-qc]} \BibitemShut
  {NoStop}%
\bibitem [{\citenamefont {Ezquiaga}\ \emph {et~al.}(2021)\citenamefont
  {Ezquiaga}, \citenamefont {Holz}, \citenamefont {Hu}, \citenamefont {Lagos},\
  and\ \citenamefont {Wald}}]{Ezquiaga:2020gdt}%
  \BibitemOpen
  \bibfield  {author} {\bibinfo {author} {\bibfnamefont {J.~M.}\ \bibnamefont
  {Ezquiaga}}, \bibinfo {author} {\bibfnamefont {D.~E.}\ \bibnamefont {Holz}},
  \bibinfo {author} {\bibfnamefont {W.}~\bibnamefont {Hu}}, \bibinfo {author}
  {\bibfnamefont {M.}~\bibnamefont {Lagos}},\ and\ \bibinfo {author}
  {\bibfnamefont {R.~M.}\ \bibnamefont {Wald}},\ }\bibfield  {title} {\bibinfo
  {title} {{Phase effects from strong gravitational lensing of gravitational
  waves}},\ }\href {https://doi.org/10.1103/PhysRevD.103.064047} {\bibfield
  {journal} {\bibinfo  {journal} {Phys. Rev. D}\ }\textbf {\bibinfo {volume}
  {103}},\ \bibinfo {pages} {064047} (\bibinfo {year} {2021})},\ \Eprint
  {https://arxiv.org/abs/2008.12814} {arXiv:2008.12814 [gr-qc]} \BibitemShut
  {NoStop}%
\bibitem [{\citenamefont {Cutler}\ and\ \citenamefont
  {Flanagan}(1994)}]{Cutler:1994ys}%
  \BibitemOpen
  \bibfield  {author} {\bibinfo {author} {\bibfnamefont {C.}~\bibnamefont
  {Cutler}}\ and\ \bibinfo {author} {\bibfnamefont {E.~E.}\ \bibnamefont
  {Flanagan}},\ }\bibfield  {title} {\bibinfo {title} {{Gravitational waves
  from merging compact binaries: How accurately can one extract the binary's
  parameters from the inspiral wave form?}},\ }\href
  {https://doi.org/10.1103/PhysRevD.49.2658} {\bibfield  {journal} {\bibinfo
  {journal} {Phys. Rev. D}\ }\textbf {\bibinfo {volume} {49}},\ \bibinfo
  {pages} {2658} (\bibinfo {year} {1994})},\ \Eprint
  {https://arxiv.org/abs/gr-qc/9402014} {arXiv:gr-qc/9402014} \BibitemShut
  {NoStop}%
\bibitem [{\citenamefont {Ajith}(2011)}]{Ajith:2011ec}%
  \BibitemOpen
  \bibfield  {author} {\bibinfo {author} {\bibfnamefont {P.}~\bibnamefont
  {Ajith}},\ }\bibfield  {title} {\bibinfo {title} {{Addressing the spin
  question in gravitational-wave searches: Waveform templates for inspiralling
  compact binaries with nonprecessing spins}},\ }\href
  {https://doi.org/10.1103/PhysRevD.84.084037} {\bibfield  {journal} {\bibinfo
  {journal} {Phys. Rev. D}\ }\textbf {\bibinfo {volume} {84}},\ \bibinfo
  {pages} {084037} (\bibinfo {year} {2011})},\ \Eprint
  {https://arxiv.org/abs/1107.1267} {arXiv:1107.1267 [gr-qc]} \BibitemShut
  {NoStop}%
\bibitem [{\citenamefont {Mishra}\ \emph {et~al.}(2010)\citenamefont {Mishra},
  \citenamefont {Arun}, \citenamefont {Iyer},\ and\ \citenamefont
  {Sathyaprakash}}]{Mishra:2010tp}%
  \BibitemOpen
  \bibfield  {author} {\bibinfo {author} {\bibfnamefont {C.~K.}\ \bibnamefont
  {Mishra}}, \bibinfo {author} {\bibfnamefont {K.~G.}\ \bibnamefont {Arun}},
  \bibinfo {author} {\bibfnamefont {B.~R.}\ \bibnamefont {Iyer}},\ and\
  \bibinfo {author} {\bibfnamefont {B.~S.}\ \bibnamefont {Sathyaprakash}},\
  }\bibfield  {title} {\bibinfo {title} {{Parametrized tests of post-Newtonian
  theory using Advanced LIGO and Einstein Telescope}},\ }\href
  {https://doi.org/10.1103/PhysRevD.82.064010} {\bibfield  {journal} {\bibinfo
  {journal} {Phys. Rev. D}\ }\textbf {\bibinfo {volume} {82}},\ \bibinfo
  {pages} {064010} (\bibinfo {year} {2010})},\ \Eprint
  {https://arxiv.org/abs/1005.0304} {arXiv:1005.0304 [gr-qc]} \BibitemShut
  {NoStop}%
\bibitem [{\citenamefont {Robson}\ \emph {et~al.}(2019)\citenamefont {Robson},
  \citenamefont {Cornish},\ and\ \citenamefont {Liu}}]{Robson:2018ifk}%
  \BibitemOpen
  \bibfield  {author} {\bibinfo {author} {\bibfnamefont {T.}~\bibnamefont
  {Robson}}, \bibinfo {author} {\bibfnamefont {N.~J.}\ \bibnamefont
  {Cornish}},\ and\ \bibinfo {author} {\bibfnamefont {C.}~\bibnamefont {Liu}},\
  }\bibfield  {title} {\bibinfo {title} {{The construction and use of LISA
  sensitivity curves}},\ }\href {https://doi.org/10.1088/1361-6382/ab1101}
  {\bibfield  {journal} {\bibinfo  {journal} {Class. Quant. Grav.}\ }\textbf
  {\bibinfo {volume} {36}},\ \bibinfo {pages} {105011} (\bibinfo {year}
  {2019})},\ \Eprint {https://arxiv.org/abs/1803.01944} {arXiv:1803.01944
  [astro-ph.HE]} \BibitemShut {NoStop}%
\bibitem [{\citenamefont {Bogu{\~n}{\'a}}\ and\ \citenamefont
  {Krioukov}(2024)}]{Boguna:2024ovl}%
  \BibitemOpen
  \bibfield  {author} {\bibinfo {author} {\bibfnamefont {M.}~\bibnamefont
  {Bogu{\~n}{\'a}}}\ and\ \bibinfo {author} {\bibfnamefont {D.}~\bibnamefont
  {Krioukov}},\ }\bibfield  {title} {\bibinfo {title} {{Measuring spatial
  distances in causal sets via causal overlaps}},\ }\href
  {https://doi.org/10.1103/PhysRevD.110.024008} {\bibfield  {journal} {\bibinfo
   {journal} {Phys. Rev. D}\ }\textbf {\bibinfo {volume} {110}},\ \bibinfo
  {pages} {024008} (\bibinfo {year} {2024})},\ \Eprint
  {https://arxiv.org/abs/2401.17376} {arXiv:2401.17376 [gr-qc]} \BibitemShut
  {NoStop}%
\bibitem [{\citenamefont {Contaldi}\ \emph {et~al.}(2010)\citenamefont
  {Contaldi}, \citenamefont {Dowker},\ and\ \citenamefont
  {Philpott}}]{Contaldi:2010fv}%
  \BibitemOpen
  \bibfield  {author} {\bibinfo {author} {\bibfnamefont {C.~R.}\ \bibnamefont
  {Contaldi}}, \bibinfo {author} {\bibfnamefont {F.}~\bibnamefont {Dowker}},\
  and\ \bibinfo {author} {\bibfnamefont {L.}~\bibnamefont {Philpott}},\
  }\bibfield  {title} {\bibinfo {title} {{Polarization Diffusion from Spacetime
  Uncertainty}},\ }\href {https://doi.org/10.1088/0264-9381/27/17/172001}
  {\bibfield  {journal} {\bibinfo  {journal} {Class. Quant. Grav.}\ }\textbf
  {\bibinfo {volume} {27}},\ \bibinfo {pages} {172001} (\bibinfo {year}
  {2010})},\ \Eprint {https://arxiv.org/abs/1001.4545} {arXiv:1001.4545
  [gr-qc]} \BibitemShut {NoStop}%
\bibitem [{\citenamefont
  {Tsilioukas}(2026{\natexlab{b}})}]{Tsilioukas:2026code}%
  \BibitemOpen
  \bibfield  {author} {\bibinfo {author} {\bibfnamefont {S.~A.}\ \bibnamefont
  {Tsilioukas}},\ }\href {https://doi.org/10.5281/zenodo.23610990} {\bibinfo
  {title} {{swerving\_gravitons: code for ``Can gravitational waves see causal
  set discreteness?''}}} (\bibinfo {year} {2026}{\natexlab{b}}),\ \bibinfo
  {note} {version 1.0.0}\BibitemShut {NoStop}%
\end{thebibliography}%

\end{document}